\documentclass[12pt]{article}
\usepackage{graphicx}
\def\hybrid{\topmargin 0pt      \oddsidemargin 0pt
        \headheight 0pt \headsep 0pt
       \voffset-1cm
        \textwidth 6.25in       % A4 paper
       \textheight 9.5in       % A4 paper
        \marginparwidth 0.0in
        \parskip 5pt plus 1pt   \jot = 1.5ex}
\catcode`\@=11
\def\marginnote#1{}

\newcount\hour
\newcount\minute
\newtoks\amorpm
\hour=\time\divide\hour by60
\minute=\time{\multiply\hour by60 \global\advance\minute by-\hour}
\edef\standardtime{{\ifnum\hour<12 \global\amorpm={am}%
        \else\global\amorpm={pm}\advance\hour by-12 \fi
        \ifnum\hour=0 \hour=12 \fi
        \number\hour:\ifnum\minute<10 0\fi\number\minute\the\amorpm}}
\edef\militarytime{\number\hour:\ifnum\minute<10 0\fi\number\minute}

\def\draftlabel#1{{\@bsphack\if@filesw {\let\thepage\relax
   \xdef\@gtempa{\write\@auxout{\string
      \newlabel{#1}{{\@currentlabel}{\thepage}}}}}\@gtempa
   \if@nobreak \ifvmode\nobreak\fi\fi\fi\@esphack}
        \gdef\@eqnlabel{#1}}
\def\@eqnlabel{}
\def\@vacuum{}
\def\draftmarginnote#1{\marginpar{\raggedright\scriptsize\tt#1}}

\def\draftlabel#1{{\@bsphack\if@filesw {\let\thepage\relax
   \xdef\@gtempa{\write\@auxout{\string
      \newlabel{#1}{{\@currentlabel}{\thepage}}}}}\@gtempa
   \if@nobreak \ifvmode\nobreak\fi\fi\fi\@esphack}
        \gdef\@eqnlabel{#1}}
\def\@eqnlabel{}
\def\@vacuum{}
\def\draftmarginnote#1{\marginpar{\raggedright\scriptsize\tt#1}}

\def\draft{\oddsidemargin -.5truein
        \def\@oddfoot{\sl preliminary draft \hfil
        \rm\thepage\hfil\sl\today\quad\militarytime}
        \let\@evenfoot\@oddfoot \overfullrule 3pt
        \let\label=\draftlabel
        \let\marginnote=\draftmarginnote
   \def\@eqnnum{(\theequation)\rlap{\kern\marginparsep\tt\@eqnlabel}%
\global\let\@eqnlabel\@vacuum}  }

\def\numberbysection{\@addtoreset{equation}{section}
        \def\theequation{\thesection.\arabic{equation}}}

\def\underline#1{\relax\ifmmode\@@underline#1\else
        $\@@underline{\hbox{#1}}$\relax\fi}

\def\titlepage{\@restonecolfalse\if@twocolumn\@restonecoltrue\onecolumn
     \else \newpage \fi \thispagestyle{empty}\c@page\z@
        \def\thefootnote{\fnsymbol{footnote}} }

\def\endtitlepage{\if@restonecol\twocolumn \else  \fi
        \def\thefootnote{\arabic{footnote}}
        \setcounter{footnote}{0}}  %\c@footnote\z@ }
\relax

\numberbysection
\hybrid

\newfont{\Bbb}{msbm10 scaled 1\@ptsize00}
\newfont{\Bbbb}{msbm7 scaled 1\@ptsize00}
\newcommand{\CC}{\mbox{\Bbb C}}

\newcommand{\DDD}{\raise-1pt\hbox{$\mbox{\Bbbb D}$}}

\newcommand{\TT}{\mbox{\Bbb T}}

\newcommand{\UUU}{\raise-1pt\hbox{$\mbox{\Bbbb U}$}}

\newcommand{\ZZ}{\mbox{\Bbb Z}}
\newcommand{\z}{\raise-1pt\hbox{$\mbox{\Bbbb Z}$}}

\newcommand{\sss}{\raise-1pt\hbox{$\mbox{\Bbbb S}$}}
\newcommand{\LLL}{\mbox{\Bbb L}}

\def\beq{\begin{equation}}
\def\eeq{\end{equation}}
\def\p{\partial}

\newtheorem{theorem}{Theorem}[section]
\newtheorem{lemma}{Lemma}[section]
\newtheorem{lemma-definition}{Lemma-Definition}[section]

\newtheorem{remark}{Remark}[section]

\newtheorem{definition}{Definition}[section]
\newtheorem{proposition}{Proposition}[section]

\def\res{\mathop{\hbox{res}}\limits}

\def\square{\hfill
{\vrule height6pt width6pt depth1pt} \break \vspace{.01cm}}

\begin{document}

\begin{titlepage}

\title{Elliptic solitons in KP hierarchy revisited}

\author{V. Prokofev\thanks{
Skolkovo Institute of Science and Technology, 143026, Moscow, Russia,
and National Research University Higher School 
of Economics, 20 Myasnitskaya Ulitsa,
Moscow 101000, Russia; 
e-mail: $\phantom{aaaaa}$ vadprokofev@gmail.com}
\and
A.~Zabrodin\thanks{
National Research University Higher School of Economics,
20 Myasnitskaya Ulitsa,
Moscow 101000, Russia;
%and
%NRC ``Kurchatov institute'', Moscow, Russia;
e-mail: zabrodin@itep.ru}}

\date{December 2026}
\maketitle

%\vspace{-7cm} \centerline{ \hfill ITEP-TH-??/26}\vspace{7cm}

\begin{abstract}

We discuss a class of solutions to the KP hierarchy which are 
called solitons on an elliptic background, or simply 
``elliptic solitons''.
The need to return to the discussion of such solutions 
is caused by the fact that, in our opinion, 
their true place among the whole variety of KP solutions, 
as well as the relationship between the various methods 
of their construction available in the literature, have not been fully understood. Despite the fact that many
relevant formulas have already been written in the literature in one
or another form, they need a deeper understanding based 
on embedding into  
the general algebra-geometrical method of solving
nonlinear integrable equations developed by Krichever. 
In this paper, elliptic solitons
are constructed, in line with the general theory of algebra-geometric
(``finite gap'') integration, 
using Baker-Akhiezer functions on elliptic curves and on elliptic
curves with a number of ``infinitely thin handles'',
similar to how this goes in the case 
of ordinary solitons, with the Riemann sphere instead of elliptic curves.
Explicit formulas in terms of Jacobi theta-functions 
are obtained for tau- and Baker-Akhiezer functions 
corresponding to solutions from this class. Trigonometric
and rational degenerate cases are also discussed.

\end{abstract}

\end{titlepage}

\vspace{5mm}

%

%\newpage
\tableofcontents

\vspace{5mm}

\section{Introduction}

Soliton solutions of integrable nonlinear partial differential 
equations (PDE) have always played and continue 
to play a very important role in the theory and its applications.
For example, solutions of the soliton type to
equations of the Kadomtsev-Petviashvili (KP) hierarchy 
provide a large supply of exact solutions, which can be described by completely explicit formulas using elementary functions.
Solitons are usually localized (in one or more directions) 
excitations that propagate in space over time and interact with  
each other, subsequently retaining their shapes.

The problem of finding periodic exact solutions 
turned out to be much more difficult. 
The progress
in this direction required a significant involvement
of the apparatus and methods of 
the theory of Riemann surfaces, i.e., algebraic curves over $\CC$
(see, e.g., review \cite{DMN76} and references therein).

A unified approach to integration of nonlinear integrable 
PDE's by methods of algebraic geometry was developed by Krichever 
in 1977 \cite{Krichever77,Krichever77a}. 
In the application to the KP hierarchy, the essence 
of the method is as follows.
Exact periodic and 
quasi-periodic solutions to equations of the KP hierarchy 
are constructed starting from certain algebra-geometrical data:
a smooth algebraic curve $\Gamma$ of a finite genus $g$
(a Riemann surface) 
with a marked point $P_0 \in \Gamma$ and a 
local parameter in a vicinity of this 
point. That is why such solutions are sometimes 
called ``algebra-geometrical''.
Explicit formulas for solutions can be written in terms of 
the Riemann theta-functions, with the corresponding 
Riemann matrix being
the matrix of periods of holomorphic differentials 
on $\Gamma$ (for a good comprehensive review see
\cite{Dubrovin81}). However, 
these formulas are mostly of theoretical rather 
than practical importance, since they
are far from being as explicit as soliton 
solutions and in general 
are poorly adapted for working with them.

For example, the tau-function $\tau (t_1, t_2, t_3, \ldots )$ 
(the universal dependent variable of the KP hierarchy) of an 
algebra-geometrical solution corresponding
to a smooth Riemann surface $\Gamma$ 
of genus $g$ has the following general
form:
\beq\label{tau1}
\tau (t_1, t_2, t_3, \ldots )=e^{Q(t_1, t_2, t_3, \ldots )}\,
\Theta \Bigl ( \sum_{k\geq 1}t_k \vec U_k +\vec Z\Bigr | T \Bigr ),
\eeq
where $\Theta \bigl (\ldots \bigr )$ is the Riemann theta-function
with a $g\times g$ Riemann matrix $T$ built from periods of
holomorphic differentials on $\Gamma$, 
$\vec U_k =(U_k^{(1)}, \ldots , U_k^{(g)})$ 
are $g$-dimensional vectors whose components are periods of certain
meromorphic differentials with high order poles
at the marked point $P_0$ and $\vec Z$ is an arbitrary 
$g$-dimensional constant
vector. Lastly, $Q(t_1, t_2, t_3, \ldots )$ 
in the exponential pre-factor is 
a certain quadratic function of the variables $t_j$. 
Any dependent variable can be expressed through the tau-function 
by taking its
partial derivatives with respect to the $t_j$'s.
The variable $t_1$ is
usually identified with the space variable $x$. 

From the point of view of the general theory, soliton solutions
are degenerations of algebra-geometrical ones corresponding to 
degeneracy of a smooth Riemann surface of genus $g\geq 1$ to
a singular (rational) one which can be thought of as
the Riemann sphere with $g$ infinitesimally thin 
``handles''. In the simplest situation each such ``handle'' 
glues together a pair of points $p, q\in \CC$. In the case
when there are $N$ such infinitely thin ``handles'' attached
to the Riemann sphere, expression (\ref{tau1}) for the tau-function
boils down into
\beq\label{tau2}
\tau (t_1, t_2, t_3, \ldots )=\det_{N\times N}
\left(\delta_{ij}+
\frac{\beta_i \exp \Bigl (\sum_{k}t_k(p_i^k\! -\! q_i^k)
\Bigr )}{p_i-q_j}
\right ),
\eeq
which is the well-known form of the simplest $N$-soliton solutions
to the KP hierarchy. Here $\beta_i, p_i, q_i$ are free parameters of
the solution ($3N$ parameters in total). 

Elliptic curves occupy an intermediate position between 
the Riemann sphere and general Riemann surfaces. 
Although these are curves of positive genus $g=1$ with
homologically nontrivial cycles, 
they nevertheless allow for an explicit description of 
meromorphic functions and sections of vector 
bundles in terms of classical Jacobi theta-functions 
or Weierstrass functions, 
convenient for analytical methods of work, 
in contrast to much less explicit formulas in terms
of Abel map and Riemann theta-functions for curves of genus $g\geq 2$.

The main reason that analytical work with elliptic 
curves is much easier and more explicit 
than for curves of higher genus is the fact 
that a smooth elliptic curve is isomorphic to its Jacobian, 
which is a torus $\TT$ of real dimension 2, 
realized as a factor of the complex plane over 
a lattice of periods $\LLL$: $\TT = \CC /\LLL$. This fact allows one to 
introduce a global parameter $z\in \CC$ on the elliptic curve,
which is simply the complex coordinate on the torus. In terms 
of this natural coordinate, 
the holomorphic differential $d\omega$ is just
$d\omega =dz$, and the Abel map is $A(P)=\int_{Q_0}^P d\omega =
\int_{z_0}^z d\zeta =z-z_0$, where $z_0$ and $z$ are coordinates
of the points $Q_0$ and $P$.
With these simplifications in mind, 
we will immediately identify an elliptic curve with its Jacobian
$\TT$ and will work exclusively with the coordinate $z\in \TT$.

In the case $g=1$, for the torus with the natural 
global coordinate
$z$, the general formula (\ref{tau1}) 
for the tau-function greatly simplifies 
to yield
\beq\label{tau3}
\tau^{(0)} (t_1, t_2, t_3, \ldots )=e^{Q(t_1, t_2,\ldots )}
\theta_1(t_1 + q_0|\tau ),
\eeq
where $\theta_1(z|\tau )$ is the odd Jacobi theta-function 
with a modular parameter $\tau$ and $q_0$ is
an arbitrary constant. (The theta-function is defined in the
appendix, see equations (\ref{Bp1}) or (\ref{infprod}).) 

By analogy with the construction of soliton solutions 
based on the Riemann sphere, it is natural to 
consider a class of solutions obtained by 
gluing infinitely thin ``handles'' to the torus. 
This is exactly the class of solutions that are called 
{\it elliptic solitons}, or solitons on an elliptic background.
The tau-function of such solutions has the form
\beq\label{tau4}
\tau^{(N)}({\bf t})=\tau^{(0)}({\bf t})\,
\det_{N\times N}\left [\delta_{ij}+\beta_i\phi \Bigl (p_i\! -\! 
q_j, -x\! -\! q_0 \Bigr )
e^{\Xi ({\bf t}, p_i)-\Xi ({\bf t}, q_i)}\right ],
\eeq
where ${\bf t}=\{t_1, t_2, t_3, \ldots \}$ is the set of time
variables,
$\tau^{(0)}({\bf t})$ is the ``seed'' tau-function (\ref{tau3}),
$\phi (u,x)$ is the Kronecker 
function defined in (\ref{kronecker}) (known also as the 
elliptic Cauchy kernel)
and $\Xi ({\bf t}, z)$ is a certain
linear function of the variables $t_j$ explicitly defined in (\ref{E4}).

It should be noted that KP tau-functions of the form (\ref{tau4}) 
are known in the existing literature. They have been obtained 
by different methods, and have been discussed 
from different perspectives.
In the works \cite{NA10}-\cite{SF26} solutions based on the 
elliptic Cauchy kernel have been constructed in the framework of 
the so-called direct linearization
method \cite{FA83,NQC83}. Note also that 
elliptic solitons in the KdV equation 
were considered in \cite{BJT23}.
Despite the fact that many
relevant formulas have already been written there,
the real place of the solutions obtained 
among the variety of all KP solutions 
has not been fully understood.
On the other hand, in papers \cite{K24,N24}, 
KP solutions were studied,
corresponding to Riemann surfaces of arbitrary genus,
some of whose cycles are degenerate, 
which can be interpreted as gluing of infinitely thin handles.
Solitons on an elliptic background were briefly 
considered there as a particular case. 
Their discussion in the context of the technique of pseudo-differential operators is contained in the later paper \cite{K23}.
The approach of  
\cite{N24} was based on the representation of the KP hierarchy
as a dynamical system on an infinite-dimensional 
Grassmannian \cite{SS82,SW85} (this approach was 
adopted and applied to the algebraic-geometric solutions in 
\cite{HE11}). At the same time, the connection 
with the constructions of works \cite{NA10}-\cite{SF26} remained 
obscure.
The question of how to obtain the solutions 
found within the framework of the 
general Krichever method was also not entirely clear.

As for the present work, we must immediately warn the reader that
this article hardly contains any new formulas 
related to the subject. What is really new in our work 
relates more to the method of obtaining the solutions.
Namely, in our approach, elliptic solitons
are naturally embedded into the context of 
the algebra-geometrical methods of 
constructing solutions to the KP hierarchy developed by
Krichever. It seems to us that this brings 
the necessary clarity to the whole construction.

To avoid a misunderstanding, we should note one more thing.
In some literature, the term ``elliptic solitons'' and,
more generally, ``elliptic solutions'' to integrable 
equations, is often understood, after Treibich and Verdier \cite{TV},
as those solutions that are elliptic, i.e. 
doubly-periodic in the complex plane, 
in one of the variables (usually, a space variable $x$). 
The study of such solutions has been initiated in the seminal paper 
\cite{AMM77} by Airault, McKean and Moser and further 
developed by Krichever and other authors.
These works revealed a deep connection with 
integrable many-body systems of particles 
such as the Calogero-Moser and Ruijsenaars-Schneider models.
We would like to emphasize that the class of solutions just mentioned 
above in this paragraph
has (almost) nothing in common with elliptic solitons that 
are the subject of this paper. According to the Krichever
approach, ``elliptic solitons'' in the sense of Treibich and Verdier
are constructed starting from a class of Riemann surfaces 
obtained from the Riemann sphere by attaching
$g\geq 1$ {\it non-degenerate} (i.e., thick) ``handles'' to it.
On the contrary, elliptic solitons, which are discussed in 
this article, correspond to a Riemann surface of genus 1 (a torus)
with $N$ degenerate (i.e, infinitely thin) ``handles''.
It seems to us that the name ``elliptic solitons'' 
is much more appropriate for this latter class of solutions, 
rather than the one to which the works \cite{TV,AMM77} are devoted.

Let us describe in a little more detail the method 
that is used in this paper. It is based on the 
construction of the Baker-Akhiezer function on a Riemann surface and 
solving linear problems for it, 
the compatibility of which is equivalent 
to nonlinear equations of the hierarchy.
The Baker-Akhiezer function $\psi (P, {\bf t})$, as a function
of a point $P$ 
on a Riemann surface $\Gamma$ of genus 
$g\geq 1$, is a kind of analogue 
of an exponential function on the Riemann sphere. 
However, unlike the latter, in addition to an essential 
singularity at a marked point parametrized by 
the variables ${\bf t}=\{t_1, t_2, \ldots \}$, 
it must have $g$ poles (counted 
with multiplicities). Remarkably, for the divisor of the 
poles in general position, the Baker-Akhiezer function is unique,
up to a common constant multiplier, and can be explicitly written
in terms of the Abel map and Riemann theta-functions. 
At the same time, its uniqueness implies that it
satisfies a number of linear PDE's with respect to the variables
${\bf t}$. Since $\psi$ is a common solution of all of them 
for all $P$, these equations are compatible. As is known 
from commutation representations of the Zakharov-Shabat type,
their compatibility means solving 
the nonlinear PDE's of
the hierarchy (whose dependent variables are expressed through 
coefficients of the expansion of $\psi$ in a series
near the marked point). 
In our opinion, the best pedagogical presentation of this
method, in the context of smooth Riemann surfaces, 
is contained in Dubrovin's review \cite{Dubrovin81}.

As for the case of singular Riemann surfaces and, 
in particular, the Riemann sphere with several infinitely thin handles, 
here the general method boils down 
to imposing a number of linear conditions on 
a function $\psi$ with an essential singularity at $\infty$ and
$N$ simple poles at some points $q_i \in \CC$. 
For example, one of possible
forms of such conditions is the requirement that the linear
relations
\beq\label{int6}
\res_{z=q_i}\psi (z,{\bf t})+\beta_i \psi (p_i, {\bf t})=0,
\qquad i=1, \ldots , N,
\eeq
where $\{p_1, \ldots , p_N\}$ is another set of $N$ different
points in $\CC$ and $\beta_i$ are some fixed 
constants, hold for all ${\bf t}$.
These conditions make the
function $\psi$ unique up to a common
multiplier, and it is just an analogue of the Baker-Akhiezer
function for singular rational curves. Its explicit construction
reduces to solving a system of $N$ linear equations using Cramer's
rule. To the best of our knowledge, 
there is no comprehensive description of 
this method in application to soliton and soliton-like solutions in the existing literature (something can be found in \cite{DMKM,Z18}).
Our construction of a family of elliptic soliton solutions
is carried out by this method. 

The presentation starts with a brief account of the KP hierarchy
in Section 2, where the necessary objects are introduced: 
the pseudodifferential Lax
operator, the Zakharov-Shabat equations, the formal 
Baker-Akhiezer function, and the tau-function.
In Section \ref{section:general} the general method of constructing exact
solutions using Baker-Akhiezer functions is outlined.
The method is based on important technical  
Lemma \ref{lemma:technical}.
Our presentation here basically follows Dubrovin's 
review \cite{Dubrovin81}. However, the lemma 
is formulated and proved here in greater 
generality than in \cite{Dubrovin81}, where it was 
given in a simplified formulation suitable 
only for the KP equation itself, 
and not for the whole hierarchy.

Before proceeding to elliptic solitons, 
we found it useful to start by constructing 
ordinary soliton-like solutions using the above method. This is done
in Section 3. The presentation is organized 
in such a way that each step and almost every equation 
will have clear analogues in the next section 
in the process of constructing elliptic 
solitons using the same method. 
Since the fundamental works of the Kyoto school \cite{DJKM83,JM83}, 
it has been well known that tau-functions of KP-solitons
can be obtained by sequentially applying exponentials 
of vertex operators to a ``seed'' tau-function, which in the case of conventional soliton solutions is just a constant. Some details 
are presented in Section \ref{subsection:vertex1}
in order to give an elliptic analogue of this procedure 
later in Section \ref{subsection:ell-vertex}. In this case, 
the vertex operators are the same, 
but the ``seed'' tau-function to which they act is different:
now it is the function (\ref{tau3}).

The main part of the paper is Section 4. In Section 
\ref{subsection:ell1} we present the elliptic Baker-Akhiezer
function on a torus $\TT$ and the corresponding 
tau-function explicitly.
Section \ref{subsection:ell2} is devoted to the construction of
elliptic solitons by attaching $N$ infinitely thin ``handles'' 
to the torus $\TT$. As in the case of ordinary solitons, it basically boils down to solving a system of linear equations.
As already mentioned, in Section \ref{subsection:ell-vertex}, these 
solutions are constructed using vertex operators.
The method of vertex operators is characterized 
by simplicity and clarity, and we present 
some details of the corresponding calculations 
for purely illustrative purposes, and do not pretend 
to any novelty here. Almost all the formulas 
related to this can be found in the existing literature.

In Section 5 we consider degenerate case when elliptic functions
degenerate to trigonometric ones. In this case the ``seed solution''
(\ref{tau3}) converts into a 1-soliton solution, though, realized
in a non-standard way. The further degeneration to rational
functions is also considered. 

Section 6 contains some concluding remarks. The necessary information
about elliptic functions is outlined in the appendix.

\section{The KP hierarchy}

\subsection{The Lax-Sato formalism}

We begin with a short review of the KP hierarchy 
(see \cite{DJKM83,JM83} for more details).
The KP hierarchy is an infinite set of evolution equations in 
variables
${\bf t}=\{t_1, t_2, t_3, \ldots \}$ (``times'') for functions 
$u_1(x), u_2(x), u_3(x), \ldots $ of a variable $x\in \CC$. 
In the Lax-Sato formulation, the main object is a 
pseudo-differential operator of the form
\beq\label{kp1}
{\cal L}=\p_x +\sum_{k\geq 1}u_k(x) \p_x^{-k}.
\eeq
The equations of the KP hierarchy 
are encoded in the 
Lax equations
\beq\label{kp2}
\p_{t_m}{\cal L}=[{\cal A}_m, {\cal L}], 
\qquad {\cal A}_m=({\cal L}^m)_{\geq 0},
\eeq
where $(\ldots )_{\geq 0}$ means 
the purely differential part of a pseudo-differential
operator. In particular, we have $\p_{t_1}{\cal L}=\p_x {\cal L}$, i.e., 
$\p_{t_1}u_k =\p_x u_k$ for all $k\geq 1$. This means that the evolution in $t_1$ is simply
a shift of $x$: $u_k (x, {\bf t})=u_k(x+t_1, t_2, t_3, \ldots )$. 
In what follows we put $t_1 =x$.

An equivalent formulation of the KP hierarchy is through equations
for the differential operators ${\cal A}_j$
of the Za\-kha\-rov-\-Sha\-bat type:
\beq\label{kp3}
\p_{t_n}{\cal A}_m -\p_{t_m}{\cal A}_n +[{\cal A}_m, {\cal A}_n]=0.
\eeq
Clearly, ${\cal A}_j$ is a differential operator of $j$th order:
$\displaystyle{
{\cal A}_j =\p_x^j +\sum_{l=0}^{j-2} a_l (x)\p_x^l.}
$
The functions $a_l(x)$ here are some differential polynomials
of the $u_k$'s.
The first nontrivial equation of the hierarchy,
the KP equation itself, is usually written as
\beq\label{kp0}
3u_{yy}=\Bigl (4u_t -6uu_x -u_{xxx}\Bigr )_x,
\eeq
where $u=2u_1$ and
$x=t_1$, $y=t_2$, $t=t_3$. It is obtained from (\ref{kp3})
at $n=2$, $m=3$.

The Za\-kha\-rov-\-Sha\-bat equations (\ref{kp3}) 
are compatibility conditions of the 
auxiliary linear problems 
\beq\label{kp10}
\p_{t_j}\psi(k, {\bf t}) ={\cal A}_j \psi (k, {\bf t})
\eeq
for a function $\psi (k, {\bf t})$ depending on a spectral 
parameter $k$. Solutions to these linear problems can be found
in the form of a series
\beq\label{psi101}
\psi (k, {\bf t})= 
\left ( 1+ \frac{\xi _1({\bf t})}{k}+\frac{\xi _2({\bf t})}{k^2}
+ \ldots \right ) e^{\xi ({\bf t},k)}, \quad k\to \infty ,
\eeq
where
\beq\label{xi}
\xi ({\bf t}, k)=\sum_{n\geq 1} t_n k^n.
\eeq
Solutions to equations (\ref{kp10}) having the form (\ref{psi101})
are called formal Baker-Akhiezer functions.

\subsection{The tau-function}

An equivalent, though very differently looking, approach 
is based on the following well known
theorem.
\begin{theorem}(\cite{DJKM83,JM83})
For any common solution of the linear equations
$\p_{t_j}\psi(k, {\bf t}) ={\cal A}_j \psi (k, {\bf t})$ (\ref{kp10})
and ${\cal L}\psi(k, {\bf t})=k\psi(k, {\bf t})$ there
exists a function $\tau ({\bf t})$ such that
\beq\label{kp12}
\psi(k, {\bf t})=e^{\xi ({\bf t},k)}\, 
\frac{\tau ({\bf t}-[k^{-1}])}{\tau ({\bf t})},
\eeq
where
\beq\label{kp11}
\begin{array}{l}
{\bf t}\pm [z]=\bigl \{t_1 \pm z,  t_2 \pm 
\frac{1}{2}\, z^2,\,
t_3 \pm \frac{1}{3} z^3,\, \ldots \, \bigr \}.
\end{array}
\eeq
This function satisfies the 
generating bilinear relation 
\beq\label{kp10a}
\oint_{C_{\infty}} e^{\xi ({\bf t}-{\bf t}', k)}\tau \Bigl ({\bf t}-
[k^{-1}]\Bigr )\tau \Bigl ({\bf t}'+
[k^{-1}]\Bigr )\, dk =0
\eeq
valid for all ${\bf t},\,  {\bf t'}$,
where the contour $C_{\infty}$ is a big circle of radius $R\to \infty$
centered at the origin.
Vice versa, any solution to (\ref{kp10a}) provides 
a common solution to the linear equations
$\p_{t_j}\psi(k, {\bf t}) ={\cal A}_j \psi (k, {\bf t})$ 
and ${\cal L}\psi(k, {\bf t})=k\psi(k, {\bf t})$ given by
(\ref{kp12}).
\end{theorem}

The function $\tau ({\bf t})$ is called 
the {\it tau-function}. It serves as
a universal dependent variable of the hierarchy meaning that 
any function $u_i$ from (\ref{kp1}) is expressed through it and
its partial derivatives with respect to the 
independent variables $t_1=x, t_2, t_3, \ldots$. 
For example, $u_1=\p_x^2 \log \tau$.
The whole hierarchy is encoded in the bilinear equation 
(\ref{kp10a}) and can be obtained by expanding the left-hand side
in a series in the variables $t_j-t'_j$ as $t_j'\to t_j$.
As is seen from (\ref{kp10a}), if $\tau ({\bf t})$ is a solution,
then so is $e^{\ell ({\bf t})}\tau ({\bf t})$, where
$\ell ({\bf t})$ is any linear function of times.
Tau-functions that differ by multiplication 
by $e^{\ell ({\bf t})}$ are considered equivalent.

\begin{remark}
Starting from a KP tau-function satisfying equation (\ref{kp10a}),
one may give an alternative definition of the Baker-Akhiezer
function by equation (\ref{kp12}). In a similar way, another 
useful object can be constructed:
\beq\label{kernel}
\Psi (z, w)=
\frac{z\, \tau ([w]\! -\! [z])}{w(w-z)\tau ({\bf 0})},
\eeq
\end{remark}
which is called the Baker-Akhiezer kernel.

\subsection{General method of constructing 
solutions}\label{section:general}

The construction of exact solutions to the
KP hierarchy (not only soliton ones)
is based on the following technical lemma.

\begin{lemma}(\cite{Dubrovin81})\label{lemma:technical}
Let $\psi (k, {\bf t})$ be a series of the form (\ref{psi101}).
Then, for differential operators 
\beq\label{Ak}
{\cal A}_m= ({\cal W}\p_x^m
 {\cal W}^{-1})_{\geq 0}=\p_x^m +\sum_{j=0}^{m-2}a_j \p_x^j,
\eeq
where ${\cal W}$ is the pseudo-differential operator
\beq\label{W}
{\cal W}= 1+ \xi _1({\bf t})\p_x^{-1}+
\xi _2({\bf t})\p_x^{-2}  +\ldots \, ,
\eeq
the formal equalities
\beq\label{lemma201}
(\p_{t_m} -{\cal A}_m)\psi  (k, {\bf t}) =O(k^{-1})e^{\xi ({\bf t},k)},
\quad m\geq 2
\eeq
hold.
\end{lemma}

\noindent
{\it Proof.}
We have: $\psi ={\cal W}e^{\xi ({\bf t}, k)}$, then
$$
(\p_{t_m} -{\cal A}_m)\psi =\Bigl ((\p_{t_m} 
{\cal W}){\cal W}^{-1} +k^m -{\cal A}_m\Bigr )\psi
=\Bigl ((\p_{t_m} {\cal W}){\cal W}^{-1} +
{\cal L}^m -({\cal L}^m)_{\geq 0}\Bigr )\psi ,
$$
where ${\cal L}={\cal W}\p_x {\cal W}^{-1}$.
It is clear that the operator
$(\p_{t_m} {\cal W}){\cal W}^{-1} \! +\! 
{\cal L}^m \! -\! ({\cal L}^m)_{\geq 0}=
(\p_{t_m} {\cal W}){\cal W}^{-1} +
({\cal L}^m)_{<0}$
has the form $O(\p_x^{-1})$, so acting 
to the exponential function it gives
the factor
$O(k^{-1})$.
\square

\noindent
The coefficients of the operators ${\cal A}_k$ are certain
differential polynomials of the $\xi_i$'s. For example:
\beq\label{example}
\begin{array}{l}
{\cal A}_2 =\p_x^2 +2u_1,\quad 
{\cal A}_3 = \p_x^3 +3u_1\p_x +w ,
\end{array}
\eeq
where
\beq\label{uw}
\begin{array}{l}
u_1=- \xi _{1,x},
\\ \\
w= 3\xi_1 \xi _{1,x}-3\xi _{1,xx}-3\xi _{2,x}.
\end{array}
\eeq

\begin{remark}
The operator ${\cal W}$ is called the {\it dressing operator}.
The Lax operator (\ref{kp1}) is the
``dressed'' bare operator $\p_x$:
${\cal L}={\cal W}\p_x {\cal W}^{-1}$, then
${\cal A}_m= ({\cal W}\p_x^m
{\cal W}^{-1})_{\geq 0}$, as in (\ref{Ak}).
Note that the $\psi$-function $\psi ={\cal W}e^{\xi ({\bf t}, k)}$
is an eigenfunction of the Lax operator:
${\cal L}\psi (k, {\bf t})=k\psi (k, {\bf t})$.
\end{remark}

Lemma \ref{lemma:technical} 
allows us to construct exact solutions
to the KP hierarchy using methods of linear algebra. 
Assume that the space of
$\psi$-functions with expansions of the form
$(\ref{psi101})$ (defined by imposing certain requirements on
analytic properties of these functions as functions of the complex variable 
$k$) is {\it one-dimensional}, i.e. there is only one such function
up to multiplication by a constant. Assume also that the operators 
${\cal A}_k$ preserve this space.
Then the form of the right-hand sides of 
formal equalities (\ref{lemma201}) implies that they are equal to zero
{\it identically}, not only up to terms of the form
$O(k^{-1})e^{\xi ({\bf t}, k)}$ as $k\to \infty$. 
Therefore, equations (\ref{lemma201}) mean that 
the function 
$\psi (k, {\bf t})$ is an exact common solution to the 
linear equations $\p_{t_k}\psi ={\cal A}_k\psi$ for all $k$, i.e.,
they are compatible. Since their compatibility
is equivalent to equations of the KP hierarchy, 
any such solution for $\psi$, which is now a well defined function
(called the {\it Baker-Akhiezer function}),
not just a formal series, generates a solution 
to the hierarchy.

\section{Soliton solutions to KP hierarchy}\label{section:soliton}

\subsection{Soliton solutions as corresponding 
to sphere with infinitely thin handles}

Here we show how the general method described in Section
\ref{section:general} works for soliton solutions.

Given $\xi ({\bf t}, k)$ of the form (\ref{xi}) (for simplicity
we assume that it is a polynomial in $k$, i.e., only a finite
number of $t_j$'s are nonzero),
consider the linear space of functions
$\psi =\psi (k)$, $k\in \CC$, which are meromorphic 
everywhere except infinity and such that:
\begin{itemize}
\item[$\mbox{a}$)]
The function $\psi (k) e^{-\xi ({\bf t}, k)}$ is regular at $k=\infty$;
\item[$\mbox{b}$)]
The function $\psi$ has not more than 
$N$ simple poles at some points
$q_j\in \CC$, $j=1, 2, \ldots , N$  
and is holomorphic everywhere in the extended 
complex plane except $\infty$;
\item[$\mbox{c}$)]
For $N$ distinct points $p_i\in \CC$ such that 
$p_i \neq q_j$ for all $i,j$ the relations
\beq\label{cond2}
\res_{k=q_j} \psi (k)+\beta_j\psi (p_j)=0, \quad j=1, 2, \ldots , N
\eeq
hold for all {\bf t}.
\end{itemize}

\begin{figure}[t]
\centering{\includegraphics[scale=1.3]{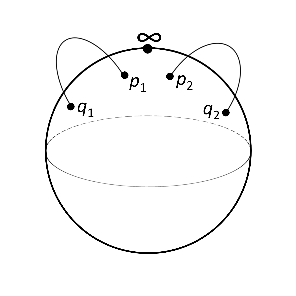}}
\vspace{1cm}
\caption{The Riemann sphere with $N=2$ infinitely thin ``handles''.}
\label{figure:sphere}
\end{figure}

\begin{remark}
Condition $\mbox{c}$) informally means that the points $p_i$ and
$q_i$ on the Riemann sphere are linked by an infinitesimally
thin ``handle'' (see Fig. \ref{figure:sphere}).
\end{remark}

The general form of the $\psi$-function 
satisfying conditions
$\mbox{a}$), $\mbox{b}$) and 
normalized 
as $\displaystyle{\lim_{k\to \infty}\Bigl (\psi (k) 
e^{-\xi ({\bf t}, k)}\Bigr )=1}$ is
\beq\label{sol2}
\psi (k, {\bf t})=\left ( 1+ \sum_{i=1}^N \frac{w_i}{k-q_i}
\right ) e^{\xi ({\bf t}, k)}.
\eeq
Condition $\mbox{c}$) is equivalent to a linear system for 
the coefficients $w_i$:
\beq\label{sol3}
w_i \, +\, \sum_{j=1}^N 
\frac{b_i ({\bf t})  \, w_j}{p_i -q_j} =-b_i ({\bf t}),
\eeq
where
\beq\label{hatbeta}
b_i ({\bf t})=\beta_i
e^{\xi ({\bf t}, p_i)-\xi ({\bf t}, q_i)}.
\eeq

In matrix form it can be written as
$
S {\sf w} =-{\sf b},
$
where ${\sf w}=(w_1, \ldots , w_N)^{T}$,
${\sf b}={\sf b}({\bf t})=
(b_1({\bf t}), \ldots , b_N({\bf t}))^{T}$ are $N$-component column
vectors and $S$ is the $N\times N$ matrix with matrix elements
\beq\label{S}
S_{ij}=\delta_{ij} +\frac{b_i}{p_i -q_j}.
\eeq
The system (\ref{sol3}) is solved using Cramer's rule:
\beq\label{sol4}
w_i =\frac{\det S^{(i)}}{\det S},
\eeq
where $S^{(i)}$ is the matrix $S$ in which 
$\mbox{$i\, $th}$ column is replaced
by the column $-{\sf b}$:
$$
S^{(i)}_{ab}=S_{ab}(1-\delta_{ib}) -b_i \delta_{ib}.
$$
Therefore, the $\psi$-function (\ref{sol2}) is
\beq\label{sol2a}
\psi (k, {\bf t})=\frac{e^{\xi ({\bf t}, k)}}{\det S}
\left (\det S +\sum_{i=1}^N \frac{\det S^{(i)}}{k-q_i}\right ).
\eeq

\begin{lemma}\label{lemma:detpsisol}
Let ${\sf r}(k)$ be the row vector 
$$
{\sf r}(k)=\Bigl (\frac{1}{k-q_1}, \ldots , \frac{1}{k-q_N}\Bigr ),
$$
then the following determinant representation of the $\psi$-function
(\ref{sol2}) holds:
\beq\label{sol5}
\psi (k, {\bf t})=e^{\xi ({\bf t}, k)}\frac{\det \left (
\begin{array}{ll}
1 & {\sf r}(k) \\ 
{\sf b}({\bf t}) & S({\bf t})
\end{array} \right )}{\det S({\bf t})}.
\eeq
\end{lemma}

\noindent
{\it Proof.} Expanding the determinant in the numerator by the first
row, we get (\ref{sol2a}).
\square

\begin{theorem}\label{theorem:detpsisol}
Set
\beq\label{sol6}
\tau ({\bf t}) =\det_{N\times N} S({\bf t})=
\det_{N\times N}\left (\delta_{ij} + 
\frac{b_i({\bf t})}{p_i-q_j}\right ),
\eeq
then the $\psi$-function (\ref{sol2a}) or (\ref{sol5})
is given by the formula
\beq\label{sol7}
\psi (k, {\bf t})=e^{\xi ({\bf t}, k)} \, \frac{\tau ({\bf t}-
[k^{-1}])}{\tau ({\bf t})}.
\eeq
\end{theorem}

\noindent
{\it Proof.} 
The function 
$$
\hat \psi (k, {\bf t})=e^{-\xi ({\bf t}, k)}\psi (k, {\bf t})=
\frac{\tau ({\bf t}-[k^{-1}])}{\tau ({\bf t})}
$$
has $N$ simple poles at the points $q_1, \ldots , q_N$.
The linear space of such functions has dimension $N+1$.
Denote 
$\sigma ({\bf t})=\det S({\bf t})$
for brevity and
consider the function
\beq\label{f1a}
f(k, {\bf t})=
\frac{\sigma ({\bf t}-[k^{-1}])}{\sigma ({\bf t})}.
\eeq
We want to show that
$f(k, {\bf t})=\hat \psi (k, {\bf t})$.
The idea of the proof is to use the fact that this function
has the same $N+1$ poles as $\hat \psi (k, {\bf t})$, and thus
belongs to the same $(N+1)$-dimensional linear space.
Then it is enough to check the equality
$f(k, {\bf t})=\hat \psi (k, {\bf t})$ in $N+1$ points. The 
convenient choice of these points is $\infty , p_1, \ldots , p_N$.

We easily find:
\beq\label{sigma3a}
b_i({\bf t}-[k^{-1}])=b_i({\bf t})\,
\frac{k-p_i}{k-q_i}.
\eeq
Plugging this into (\ref{sol6}), we have:
\beq\label{sigma4a}
\sigma ({\bf t}-[k^{-1}])=
\det_{N\times N} \left (\delta_{ij}+\frac{b_i({\bf t})}{p_i-q_j}
\cdot \frac{k-p_i}{k-q_i}
\right ).
\eeq
It is obvious that $f(\infty, {\bf t})=\hat \psi (\infty, {\bf t})=1$.

So, it remains to prove that 
$f(p_i, {\bf t})=\hat \psi (p_i, {\bf t})$ for all
$i=1, \ldots , N$. To proceed, it is convenient to introduce some
more detailed notation. For clarity, we will indicate
the dependence on $N$ explicitly, writing $\tau^{(N)}({\bf t})$,
$\hat \psi^{(N)}(z, {\bf t})$, etc. 
These functions depend on $3N$ 
parameters, the totality of which will be denoted for brevity by 
$\{{\sf s}\}$:
$$\{{\sf s}\}=\{\beta_1, \ldots , \beta_N; \, p_1, \ldots , p_N;\,
q_1, \ldots , q_N\}.$$ Accordingly, we will write
$\tau^{(N)}({\bf t})=\tau^{(N)}({\bf t}|\{{\sf s}\} )$,
$\hat \psi^{(N)}(z, {\bf t})=\hat \psi^{(N)}(z, 
{\bf t}|\{{\sf s}\})$, etc. 
The set of $3N-3$ parameters in which the triple 
$\beta_i, p_i, q_i$
is excluded will be designated as $\{{\sf s}\}_i$:
$\{{\sf s}\}_i=\{{\sf s}\}\setminus \{\beta_i, p_i, q_i\}$.

We will prove the equalities $f^{(N)}(p_i, {\bf t})=
\hat \psi^{(N)}(p_i, {\bf t})$ using induction in $N$. The basis
of induction is the obvious equality $f^{(0)}(z, {\bf t})=
\hat \psi^{(0)}(z, {\bf t})$.
Next, we write (\ref{sol5}) in a more explicit form:
\beq\label{sigma6a}
\hat \psi^{(N)}(k, {\bf t})=
\frac{1}{\sigma^{(N)}({\bf t})}
\left |
\begin{array}{ccccc}
1 & \frac{1}{k-q_1} & \frac{1}{k-q_2} & \ldots & \frac{1}{k-q_N}
\\  &&&& \\
b_1 & 1\! +\! \frac{b_1}{p_1-q_1} & \frac{b_1}{p_1-q_2} &\ldots & 
\frac{b_1}{p_1-q_N}
\\ &&&& \\
b_2 &  \frac{b_2}{p_2-q_1} & 1\! +\! \frac{b_2}{p_2-q_2} &\ldots & 
\frac{b_2}{p_2-q_N}
\\ &&&& \\
\vdots & \vdots & \vdots  & \ddots & \vdots 
\\ &&&& \\
b_N &  \frac{b_N}{p_N-q_1} &  \frac{b_N}{p_N-q_2} &\ldots & 
1\! +\!\frac{b_N}{p_N-q_N}
\end{array}
\right |.
\eeq
To find $\hat \psi^{(N)}(p_i, {\bf t})$, 
multiply the $(i+1)$th row by $b_i^{-1}$ and subtract it from the first
row. Then only one non-zero element remains in the first row,
and the $(N\! +\! 1)\times (N\! +\! 1)$ determinant reduces to
an $N\! \times \! N$ one:
\beq\label{sigma7a}
\hat \psi^{(N)}(k, {\bf t}|\{{\sf s}\})\Bigl |_{k=p_i}
=
\frac{\sigma^{(N-1)}({\bf t}
|\{{\sf s}\}_i)}{\sigma^{(N)}({\bf t}|\{{\sf s}\})}\,
\hat \psi^{(N\! -\! 1)}(k, {\bf t}|\, \{{\sf s}\}_i)\Bigr |_{k=p_i}
\eeq
for all $i=1, \ldots , N$.
From the determinant representation (\ref{sigma4a}) ,
it is immediately clear that the same relations hold for 
the values of the function $f^{(N)}(k, {\bf t})$ at the points
$p_j$. Therefore, from 
$f^{(N\! -\! 1)}(k, {\bf t})=\hat \psi^{(N\! -\! 1)}(k, {\bf t})$
it follows that
$f^{(N)}(k, {\bf t})=\hat \psi^{(N)}(k, {\bf t})$,
which completes the induction.
\square

\noindent
The assertion of Theorem \ref{theorem:detpsisol} means that 
$\tau ({\bf t})=\det S({\bf t})$ is the tau-function of the 
$N$-soliton solution.

\begin{proposition}\label{proposition:N-sol}
Explicitly, the tau-function $\tau^{(N)}({\bf t})$ for an $N$-soliton
solution is given by 
\beq\label{N-sol}
\tau^{(N)}({\bf t})=1+ \sum_{m=1}^N \sum_{i_1< \cdots < i_m}^N
\Bigl (\prod_{\gamma =1}^m 
\frac{b_{i_{\gamma}}({\bf t})}{p_{i_{\gamma}}-q_{i_{\gamma}}}\Bigr )
\prod_{\mu <\nu}^N a_{i_{\mu} i_{\nu}},
\eeq
where
\beq\label{v4}
a_{ij}=\frac{(p_i-p_j)(q_j -q_i)}{(p_i-q_j)(p_j -q_i)}.
\eeq
\end{proposition}

\noindent
The proof is well known. It is based on the representation 
of the determinant $\det (I +M)$ as sum of all diagonal minors
of the matrix $M$ and the fact that $M$ is the Cauchy matrix
multiplied by a diagonal matrix. The determinant of a Cauchy
matrix is
\beq\label{c1}
\det_{n\times n} \Bigl (\frac{1}{p_i-q_j} \Bigr )=
\Bigl ( \prod_{l=1}^n \frac{1}{p_l -q_l}\Bigr )\,
\prod_{a<b}^n 
\frac{(p_a-p_b)(q_b-q_a)}{(p_a-q_b)(p_b-q_a)}.
\eeq

\begin{remark}
The $3N$-parametric family of solutions constructed
in this section is the simplest
example of KP solitons.
By construction, the $\psi$-function given by (\ref{sol5})
is the Baker-Akhiezer function for the $N$-soliton solution
with parameters $\{\beta_i\}$, $\{p_i\}$, $\{q_i\}$.
More general soliton-like solutions can be obtained within the
same approach by imposing more complicated than (\ref{cond2})
linear relations on values of the $\psi$-function (for example,
involving values of $\psi$ in more than one point).
\end{remark}

\subsection{Soliton solutions via vertex operators}
\label{subsection:vertex1}

A vertex operator $\hat X(z;w)$ \cite{Kac} is an operator of the form
\beq\label{v1}
\begin{array}{lll}
\hat X(z;w)& = &
\displaystyle{
\exp \Bigl ( \sum_{k\geq 1} t_k (z^k -w^k)\Bigr )
\exp \Bigl ( -\sum_{k\geq 1}\frac{1}{k} (z^{-k} -w^{-k})
\p_{t_k} \Bigr )}
\\ && \\
&& =\, e^{\xi ({\bf t}, z)-\xi ({\bf t}, w)}\,
e^{-\xi (\tilde \p , z^{-1}) + \xi (\tilde \p , w^{-1})},
\end{array}
\eeq
where
$\tilde \p =\{\p_{t_1}, \, \frac{1}{2}\p_{t_2}, \, \frac{1}{3}\p_{t_3},\,
\ldots \}.
$
The following property of the vertex operators is well known:

\begin{proposition}
It holds
\beq\label{v2}
\hat X(p_n, q_n) \, \cdots \, \hat X(p_1, q_1) =
\hat X (p_1, \ldots , p_n; q_1, \ldots , q_n)\prod_{i<j}^n a_{ij},
\eeq
where
\beq\label{v3}
\begin{array}{l}
\displaystyle{
\hat X (p_1, \ldots , p_n; q_1, \ldots , q_n)=
\exp \left (\sum_{l=1}^n \Bigl (\xi ({\bf t}, p_l) -\xi ({\bf t}, q_l)
\bigr )\right )}
\\ \\
\phantom{aaaaaaaaaaaaaaaaaaaaaaaaaaa}
\times \,\, \displaystyle{\exp \left (-\sum_{l=1}^n 
\Bigl (\xi (\tilde \p , p_l^{-1}) -\xi (\tilde \p , q^{-1}_l)
\bigr )\right )}
\end{array}
\eeq
and $a_{ij}$ is given by (\ref{v4}).
In particular,
$
\hat X^2(p, q)=0.
$
\end{proposition}

\noindent
The proof is based on the identity
$$
e^{\pm \xi (\tilde \p , z^{-1})} e^{-\xi ({\bf t}, w)}=
\Bigl (1-\frac{w}{z} \Bigr )^{\pm 1} 
e^{-\xi ({\bf t}, w)}
e^{\pm \xi (\tilde \p , z^{-1})}.
$$

\begin{theorem}(\cite{DJKM83,JM83})\label{theorem:vertex1}
The $N$-soliton tau-function (\ref{N-sol}) is obtained by 
sequential action of operators
$e^{\tilde \beta_i \hat X(p_i; q_i)}$ to
the trivial constant tau-function $\tau^{(0)}=1$:
\beq\label{v6}
\tau^{(N)}({\bf t})=e^{\tilde \beta_N \hat X(p_N; q_N)}
\, \cdots \, 
e^{\tilde \beta_1 \hat X(p_1; q_1)}\, 1, \quad
\tilde \beta_i =\frac{\beta_i}{p_i-q_i}.
\eeq
\end{theorem}

\noindent
{\it Proof.} Since $\hat X^2(p; q)=0$, we have:
\beq\label{v7}
e^{\tilde \beta_i \hat X(p_i; q_i)}=
1+\frac{\beta_i}{p_i-q_i} \, \hat X(p_i; q_i),
\eeq
and equation (\ref{v6}) can be written in the form 
$\tau^{(N)}=\hat R^{(N)} \tau^{(0)}$, where the operator
$\hat R^{(N)}$ is
\beq\label{v8}
\begin{array}{lll}
\hat R^{(N)}&=&\left (1+\frac{\beta_N}{p_N -q_N}\,
\hat X(p_N; q_N)\right ) \, \cdots \, 
\left (1+\frac{\beta_1}{p_1 -q_1}\,
\hat X(p_1; q_1)\right )
\\ && \\
& =\, &
\displaystyle{
1+ \sum_{m=1}^N \sum_{i_1< \cdots < i_m}^N
\Bigl (\prod_{\gamma =1}^m 
\frac{\beta_{i_{\gamma}}}{p_{i_{\gamma}}-
q_{i_{\gamma}}}\Bigr )
\hat X(p_{i_m}; q_{i_m})\, \cdots \, \hat X(p_{i_1}; q_{i_1})
}
\\ && \\
& =\, &
\displaystyle{
1+ \sum_{m=1}^N \sum_{i_1< \cdots < i_m}^N
\Bigl (\prod_{\gamma =1}^m 
\frac{\beta_{i_{\gamma}}}{p_{i_{\gamma}}-
q_{i_{\gamma}}}\Bigr )\, \Bigl (\prod_{\mu <\nu }^m 
a_{i_{\mu}i_{\nu}}\Bigr )\, 
\hat X (p_{i_1}, \ldots , p_{i_m}; q_{i_1}, \ldots , q_{i_m}).
}
\end{array}
\eeq
Acting by the right-hand side to the constant function 
$\tau^{(0)}({\bf t})=1$,
we get (\ref{N-sol}).
\square

\section{Elliptic KP solitons}

\subsection{Solutions based on a smooth elliptic curve}
\label{subsection:ell1}

Let us begin with KP solutions constructed, according to 
general Krichever's method \cite{Krichever77,Krichever77a}, 
from an elliptic curve $\Gamma$ 
realized as the factor $\CC /\LLL$ of the complex
plane over a lattice $\LLL$ with the basis vectors 
$1$ and $\tau$ with ${\rm Im}\, \tau >0$. The elliptic curve
can be identified with its Jacobian which is the torus
$\TT  =\CC /\LLL$. 
In addition to the curve, the associated data to be
fixed in Krichever's construction are: 
a marked point $P_0$ on the curve and a 
local parameter in its vicinity. In our case it is convenient
to choose $P_0=0$ and take $z$ as a local parameter 
(which is also the global parameter on the torus).

Let $\theta_1(z)=\theta_1(z|\tau )$ be the odd Jacobi's 
theta-function and 
\beq\label{Ej}
E_j(z)=\p_z^{j}\log \theta_1(z), \quad j\geq 1.
\eeq
The functions $E_j(z)$ with $j\geq 2$ are
double-periodic. The function $E_1$ plays a distinguished role.
When shifting $z$ by the period $\tau$, 
a certain constant is added to the function $E_1(z)$ (see the appendix).
Its expansion near $z=0$ is
\beq\label{E1}
E_1(z)=z^{-1}+ \sum_{k\geq 1}\frac{c_{1,k}}{k}z^{k}.
\eeq
It is an odd function, so $c_{1,k}=0$ for even $k$.
We also need the functions
\beq\label{E2}
\Omega_j(z)=\frac{(-1)^{j-1}}{(j-1)!} \, E_j(z) +
\frac{c_{1, j-1}}{(j-1)}.
\eeq
Their expansions near $z=0$ are as follows:
\beq\label{E3}
\Omega_{j}(z)=z^{-j}+\sum_{k\geq 1} \frac{1}{k}\, \Omega_{jk} z^k,
\eeq
where
$$
\Omega_{jk}=\frac{(-1)^{j-1} (j+k -2)!}{(j-1)! (k-1)!} 
\, c_{1, j+k-1}.
$$
It follows from (\ref{E2}) that $\Omega_{jk}=0$ if $j-k \in 2\ZZ +1$,
so $\Omega_{jk}=\Omega_{kj}$. The functions $\Omega_j$ with $j\geq 2$ 
are double-periodic while the monodromy properties of $\Omega_1$
are 
$$\Omega_1(z+1)=\Omega_1(z), \quad 
\Omega_1(z+\tau )=\Omega_1(z)
-2\pi i$$ (see (\ref{E2a}) in the appendix). 

Let us recall the definition of the Baker-Akhiezer function
adapted to elliptic curves.

\begin{definition}\label{definition:ba}
The Baker-Akhiezer function $\psi^{(0)}(z)$ 
on the torus $\TT$ with 
the coordinate $z$ is a meromorphic function on
$\TT \setminus \{0\}$ with one simple pole at some point
$q_0\in \TT \setminus \{0\}$ such that the function
$
e^{-\xi ({\bf t}, z^{-1})}\psi^{(0)}(z)
$, where $\displaystyle{
\xi ({\bf t}, z^{-1})=\sum_{j\geq 1}
t_j z^{-j}}$,
is regular in some neighborhood of the point $z=0$ including
this very point. 
\end{definition}

\noindent
In other words, the Baker-Akhiezer function has an essential
singularity at $z=0$ whose form is parametrized by the $t_j$'s.

\begin{proposition}
The Baker-Akhiezer function on the torus $\TT$ with the
essential singularity at $z=0$ as in Definition
\ref{definition:ba}
and a simple pole at $z=q_0$ 
has the form
\beq\label{Psi}
\psi^{(0)} (z, {\bf t}) 
=\exp \Bigl (\sum_{k\geq 1}t_k \Omega_k (z) \Bigr )\,
\frac{\theta_1(z-q_0 -x) \,
\theta_1(q_0)}{\theta_1(z-q_0) \, \theta_1(x+q_0)}.
\eeq
This formula (\ref{Psi}) defines it up to a common 
multiplier independent of $z$. 
\end{proposition}

\noindent
{\it Proof.} From (\ref{E3}) we see that the function
$\psi^{(0)} (z, {\bf t})$ has the required essential singularity
at $z=0$: $\psi^{(0)} (z, {\bf t})=e^{\xi ({\bf t}, z^{-1})}
\Bigl (1+ O(z)\Bigr )$ as $z\to 0$. It remains to prove that it is
a well-defined function on $\TT$, i.e. that it is double-periodic
with periods $1$ and $\tau$. For the shift $z\to z+1$ 
this is obvious. For the shift $z\to z+\tau$, the first 
(exponential) factor in (\ref{Psi}) brings the multiplier 
$e^{-2\pi i t_1}=e^{-2\pi i x}$ 
while the ratio of theta-functions is multiplied
by $e^{2\pi i x}$, so the multipliers cancel and the function
is indeed $\tau$-periodic.
The proof of uniqueness 
of the Baker-Akhiezer function up to a common multiplier
is standard (see, e.g., \cite{Dubrovin81}).
\square

\noindent
The common $z$-independent multiplier can be fixed 
by normalization.  
The Baker-Akhi\-ez\-er function (\ref{Psi}) is normalized
as in (\ref{psi101}), i.e., 
$
\lim\limits_{z\to 0}\Bigl (e^{-\xi ({\bf t}, z^{-1})}
\psi^{(0)} (z, {\bf t})\Bigr )=1.
$
Note also that $\psi^{(0)} (z, {\bf 0})=1$.

It is convenient to use the notation
\beq\label{E4}
\Xi ({\bf t}, z)=\sum_{k\geq 1}t_k \Omega_k (z)=E_1(z)x +
\sum_{k\geq 2}t_k \Omega_k (z)
\eeq
which serves as an elliptic analogue of $\xi ({\bf t}, z^{-1})$.
Indeed, 
as $z\to 0$, we have:
\beq\label{E4a}
\Xi ({\bf t}, z)=\sum_{k\geq 1}t_k z^{-k} +\sum_{j,k\geq 1}
t_j \, \Omega_{jk}\frac{z^k}{k}=
\xi ({\bf t}, z^{-1})+ O(z).
\eeq
The function
\beq\label{hatpsi0}
\hat \psi^{(0)} (z, {\bf t})=\psi^{(0)} (z, {\bf t})e^{-\Xi 
({\bf t}, z)}
\eeq
has only a simple pole at $q_0$ (the essential singularity cancels)
but it is no longer double-periodic. Instead, it is a double-Bloch
function with monodromy properties
\beq\label{mon2}
\hat \psi^{(0)} (z+1, {\bf t})=\hat \psi^{(0)} (z, {\bf t}),
\qquad
\hat \psi^{(0)} (z+\tau , {\bf t})=
e^{2\pi i x}\hat \psi^{(0)} (z, {\bf t}).
\eeq

Let $Q({\bf t})$ and $L({\bf t})$ be the following homogeneous 
quadratic and linear functions of the times:
\beq\label{QL}
\begin{array}{l}
\displaystyle{
Q({\bf t})=-\frac{1}{2}\sum_{i,j\geq 1}
\Omega_{ij}t_it_j, }
\\ \\
\displaystyle{
L({\bf t})=-\sum_{k\geq 1}\Omega_k(q_0)t_k.}
\end{array}
\eeq

\begin{proposition}\label{proposition:tau0}
Set 
\beq\label{tau0}
\tau^{(0)}({\bf t})=e^{Q({\bf t})+L({\bf t})}\theta_1(x+q_0),
\eeq
then the Baker-Akhiezer function (\ref{Psi}) is given by
\beq\label{tau1a}
\psi^{(0)}(z, {\bf t})=e^{\xi ({\bf t}, z^{-1})}
\, \frac{\tau ^{(0)}({\bf t} -[z])}{\tau ^{(0)}({\bf t})}.
\eeq
\end{proposition}

\noindent
This means that $\tau^{(0)}({\bf t})$ is the tau-function 
of the KP hierarchy corresponding to the solution determined by
the Baker-Akhiezer function (\ref{Psi}).
For the proof of this proposition (and also of Theorem
\ref{theorem:main} below) we need the following lemma.

\begin{lemma}\label{lemma:omegaij}
For the coefficients $\Omega_{ij}$ defined in (\ref{E3}) it
holds:
\beq\label{omegaij}
\exp \left (-\sum_{i,j\geq 1} \Omega_{ij} \, 
\frac{z^i \zeta^j}{i\, j} \right )=
\frac{z\, \zeta }{z-\zeta } \cdot 
\frac{\theta_1'(0) \theta_1(z\! -\! 
\zeta )}{\theta_1(z)\, \theta_1(\zeta )}.
\eeq
\end{lemma}

\noindent
{\it Proof.}
The proof is a specialization to genus $g=1$ of the proof of a similar
statement given in \cite{Z23} for curves of arbitrary genus $g\geq 1$.
Let $d_z d_{\zeta} \Omega (z, \zeta )$ be the bi-differential
with the property
$$
\res_{\zeta =0} \Bigl (\zeta^{-j} d_z d_{\zeta} \Omega (z, \zeta )\Bigr )
=-d\Omega_j(z).
$$
Explicitly, it is given by $d_z d_{\zeta} \Omega (z, \zeta )=
d_z d_{\zeta} \log \theta_1(z-\zeta )$, so we have the identity
\beq\label{id1}
d_z d_{\zeta} \log \theta_1(z-\zeta )=
\frac{dz d\zeta}{(z-\zeta )^2} -\sum_{i,j \geq 1} \Omega_{ij}
\, z^{i-1} \zeta^{j-1} dz d\zeta .
\eeq
Calculating the integral $\displaystyle{\int_0^z \int_{q_0}^\zeta 
d_z d_{\zeta} \Omega (z, \zeta )}$ in two ways (using the left-
and right-hand sides of (\ref{id1})), we get the equality
$$
\log \frac{(z-\zeta )q_0}{(z-q_0)\zeta} -\sum_{i,j\geq 1}
\frac{\Omega_{ij}}{i j} \Bigl (z^i \zeta^j - z^i q_0^j\Bigr )=
\log \frac{\theta_1(z-\zeta )\theta_1(q_0)}{\theta_1(z -q_0)
\theta_1 (\zeta)}.
$$
Letting $q_0\to 0$ here, we obtain (\ref{omegaij}).
\square

Now we can proceed with the proof of Proposition
\ref{proposition:tau0}. We have:
$$
e^{L({\bf t} -[z])-L({\bf t})}=
\frac{\theta_1(z)\, 
\theta_1(q_0)}{z\, \theta_1'(0)\, \theta_1(q_0\! -\! z)},
\qquad
e^{Q({\bf t} -[z])-Q({\bf t})}=
\frac{z\, \theta_1'(0)}{\theta_1(z)}\,
e^{-\xi ({\bf t}, z^{-1})+\Xi ({\bf t}, z)}
$$
(the pre-factor in the second expression follows from Lemma
\ref{lemma:omegaij} in the limit $\zeta \to z$).
Plugging this into the right-hand side of (\ref{tau1a}),
we obtain the Baker-Akhiezer function (\ref{Psi}).

For completeness, we present here an explicit expression
for the Baker-Akhiezer kernel (\ref{kernel}).
Direct calculations show that
\beq\label{direct}
\begin{array}{l}
\displaystyle{
e^{Q({\bf t} -[z]+[w])} =e^{Q({\bf t})}\,
\frac{\theta_1'(0)\, (z-w)}{\theta_1 (z-w)}\,
e^{-\xi ({\bf t}, z^{-1})+\xi ({\bf t}, w^{-1})+
\Xi ({\bf t}, z)-\Xi ({\bf t}, w)},}
\\ \\
\displaystyle{
e^{L({\bf t} -[z]+[w])} =e^{L({\bf t})}\,
\frac{w\, \theta_1(z)\theta_1(q_0-w)}{z\, \theta_1(w)\theta_1(q_0-z)}.}
\end{array}
\eeq
Substituting this into (\ref{kernel}), we obtain:
\beq\label{kernel1}
\Psi (z, w)=\frac{\theta_1'(0)\, \theta_1(z)\theta_1(w-q_0)
\theta_1(z\! -\! w\! -\! q_0)}{\theta_1(q_0)\, 
\theta_1(w)\theta_1(z-q_0)\theta_1(z-w)}.
\eeq
This is a meromorphic function on the torus having two
first order poles in each of the variables $z, w$.

\subsection{Construction of elliptic solitons}
\label{subsection:ell2}

\begin{figure}[t]
\centering{\includegraphics[scale=1.3]{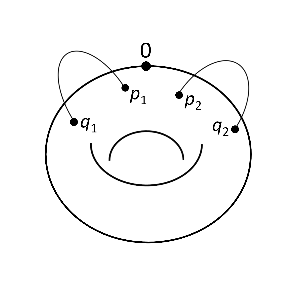}}
\vspace{1cm}
\caption{A torus with $N=2$ infinitely thin ``handles''.}
\label{figure:torus}
\end{figure}

We impose the following conditions on the $\psi$-function:
\begin{itemize}
\item[A)] 
The function 
$\psi (z) e^{-\xi ({\bf t}, z^{-1})}$ 
is regular in a neighborhood of $z=0$ (including the very point
$z=0$);
\item[B)]
The function $\psi (z)$ is a meromorphic 
function on $\TT \setminus \{0\}$. It has a simple pole at $z=q_0$,
and, in addition, not more than $N$ other 
poles (counted with multiplicities)
at some points $q_1, \ldots , q_N\in \TT$ 
and holomorphic everywhere else in $\TT \setminus \{0\}$;
\item[C)]
For $N$ distinct points $p_1, \ldots , p_N \in \TT$ such that
$p_i \neq q_j$ for all $i,j$ the relations
\beq\label{cond2a}
\res_{z=q_j} \psi (z)+\beta_j\psi (p_j)=0, \quad j=1, 2, \ldots , N
\eeq
hold for all ${\bf t}$.
\end{itemize}
Condition A) means that the function $\psi$ has essential singularity
at $z=0$, the same as the Baker-Akhiezer function has. 
Similarly to the
soliton case, condition $\mbox{C}$) 
informally means that the points $p_i$ and
$q_i$ on the torus are connected by an infinitesimally
thin ``handle'' (see Fig. \ref{figure:torus}).

Clearly, the linear space of functions 
that obey conditions A) and B) has dimension $N+1$. They can be
explicitly written as
\beq\label{ell2}
\psi (z, {\bf t})=e^{\Xi ({\bf t}, z)}
\sum_{j=0}^N\frac{\theta_1(z-q_j -x) \,
\theta_1(q_j)}{\theta_1(z-q_j) \, \theta_1(x+q_j)}\, w_j
\eeq
with $N+1$ arbitrary coefficients $w_j$.
Note that the $j=0$ term in this sum is the Baker-Akhiezer function
(\ref{Psi}) (multiplied by $w_0$).
Condition C) makes this space one-dimensional. Since it holds for all
${\bf t}$, the operators ${\cal A}_k$ preserve this space.
The required normalization as in (\ref{psi101}), i.e., 
$
\lim\limits_{z\to 0}\Bigl (e^{-\xi ({\bf t}, z^{-1})}
\psi (z, {\bf t})\Bigr )=1,
$
is achieved by
putting
\beq\label{E6}
w_0 =1-\sum_{j=1}^N w_j.
\eeq
Using the identity
$$
\begin{array}{l}
\displaystyle{
\frac{\theta_1(z-q_j -x)\theta_1(q_j)}{\theta_1(z-q_j)
\theta_1(x+q_j)}-
\frac{\theta_1(z-q_0 -x)\theta_1(q_0)}{\theta_1(z-q_0)
\theta_1(x+q_0)}}
\\ \\
\displaystyle{\phantom{aaaaaaaaa}
=\,  \frac{\theta_1(x)\, \theta_1
(z\! -\! q_j \! -\! x\! -\! q_0)\, \theta_1(z)\, 
\theta_1(q_j-q_0)}{\theta_1(x+q_j)\theta_1(x+q_0)
\theta_1(z-q_j) \theta_1(z-q_0)},}
\end{array}
$$
we represent the properly normalized function (\ref{ell2}) 
in the form
\beq\label{E7}
\psi (z, {\bf t})=\psi^{(0)} (z, {\bf t})+e^{\Xi ({\bf t}, z)}\,
\frac{ \theta_1(z)\, \theta_1(x)}{\theta_1(z-q_0)}
\sum_{j=1}^N \frac{\theta_1
(z - q_j  - x - q_0)}{\theta_1(z-q_j)
\theta_1(x+q_0)}\, v_j,
\eeq
where
$$
v_j= w_j \frac{\theta_1(q_j-q_0)}{\theta_1(x+q_j)}.
$$
This is the elliptic analogue of (\ref{sol2}).
In terms of the Kronecker function
\beq\label{E8}
\phi (z, x)=\frac{\theta'_1(0)\theta_1(z+x)}{\theta_1(z)\, \theta_1(x)}
\eeq
the $\psi$-function can be written as
\beq\label{E7a}
\psi (z, {\bf t})=\psi^{(0)} (z, {\bf t})+e^{\Xi ({\bf t}, z)}\,
\frac{\theta_1(x)}{\theta_1(q_0)}
\sum_{j=1}^N \frac{\phi (z\! -\! q_j, 
-x\! -\! q_0)}{\phi (z, -q_0)}\, v_j.
\eeq

Now it is straightforward to see that condition C) is
equivalent to the linear system
\beq\label{sysell}
y_i +B_i \sum_{j=1}^N \phi (p_i-q_j , -x-q_0) y_j 
=-B_i \phi (p_i, -x-q_0),
\eeq
where
\beq\label{E9}
\begin{array}{l}
\displaystyle{
y_i=v_i \frac{\theta_1(x)}{\theta_1(q_0)}=w_i
\frac{\theta_1(x)\theta_1(q_i-q_0)}{\theta_1(x+q_i)\theta_1(q_0)}
=-w_i\frac{\phi (q_i, -q_0)}{\phi (q_i, x)},}
\\ \\
\displaystyle{
B_i =B_i({\bf t})= \beta_i 
\frac{\theta_1(q_0-q_i)\theta_1(p_i)}{\theta_1(q_0-p_i)\theta_1(q_i)}\,
e^{\Xi ({\bf t}, p_i)-\Xi ({\bf t}, q_i)}.}
\end{array}
\eeq
According to Cramer's rule, the solution to the system
(\ref{sysell}) is 
\beq\label{yj}
y_j =y_j({\bf t})=\frac{\det S^{(j)}({\bf t})}{\det S ({\bf t})},
\eeq
where matrix elements of the matrix $S$ are
\beq\label{S1}
S_{ij}({\bf t})=\delta_{ij} +B_i ({\bf t}) \phi (p_i -q_j, -x-q_0),
\eeq
and the matrix $S^{(j)}$ is obtained from it by 
replacing the $j$th column by 
the column $-{\sf B}({\bf t})$, where
\beq\label{sfB}
{\sf B}({\bf t})
= \Bigl (B_1({\bf t}) \phi (p_1, -x\! -\! q_0) , \, \ldots , \,
B_N({\bf t}) \phi (p_N, -x\! -\! q_0) \Bigr )^{T},
\eeq
i.e., 
$
S^{(j)}_{ab}=S_{ab}(1-\delta_{jb})-B_j\delta_{jb}.
$
Introducing the function $$\hat \psi (z, {\bf t})=
\psi (z, {\bf t})e^{-\Xi ({\bf t}, z)},$$ we can write equation
(\ref{E7a}) in the form
\beq\label{E7b}
\hat \psi (z, {\bf t})=
\frac{\theta_1(z-q_0-x)\theta_1(q_0)}{\theta_1(z-q_0)\theta_1(x+q_0)}
\, +\, \frac{\theta_1(z)\theta_1(q_0)}{\theta_1(z-q_0)}
\sum_{j=1}^N 
\frac{\theta_1(z-q_j -x-q_0)}
{\theta_1(z-q_j)\theta_1(x+q_0)}\, y_j.
\eeq

The elliptic analogue of Lemma \ref{lemma:detpsisol} is as follows.

\begin{lemma}\label{lemma:detpsisol1}
Let ${\sf R}(z)$ be the row vector 
$$
{\sf R}(z)=\left (\frac{\phi (z-q_1, -x\! - \! q_0)}{\phi (z, -q_0)}, \, 
\ldots , \,  \frac{\phi (z-q_N, -x\! - \! q_0)}{\phi (z, -q_0)}\right ),
$$
and ${\sf B}({\bf t})$ be the column vector (\ref{sfB}),
then the following determinant representation of the 
$\hat \psi$-function
(\ref{E7b}) holds:
\beq\label{sol5a}
\hat \psi (z, {\bf t})=\frac{\det \left (
\begin{array}{cl}
\hat \psi^{(0)}(z) & {\sf R}(z) \\ 
{\sf B} & S
\end{array} \right )}{\det S\, },
\eeq
where we do not indicate the dependence on ${\bf t}$ 
in the right-hand side.
\end{lemma}

\noindent
The proof is similar to that of Lemma \ref{lemma:detpsisol}:
one should expand the determinant in the numerator by the first
row.

The function $\hat \psi (z, {\bf t})$ has $N+1$ simple poles 
at the points $q_0, q_1, \ldots , q_N$. Like $\hat \psi^{(0)}$,
it is a double-Bloch function with the same monodromy properties
\beq\label{mon3}
\hat \psi (z+1, {\bf t})=\hat \psi (z, {\bf t}),
\qquad
\hat \psi  (z+\tau , {\bf t})=
e^{2\pi i x}\hat \psi  (z, {\bf t}).
\eeq

\begin{theorem}\label{theorem:main}
The function
\beq\label{tau-main}
\tau ({\bf t})=\tau^{(0)}({\bf t})\det S({\bf t}),
\eeq
where $S({\bf t})$ is the $N\times N$ matrix (\ref{S1}) and 
$\tau^{(0)}$ is the tau-function of the elliptic ``seed''
solution (\ref{tau0}), is the tau-function of the KP hierarchy
for the solution with $N$ elliptic solitons defined by 
the conditions A), B), C). This means that 
the $\psi$-function (\ref{E7}) is expressed through the function
(\ref{tau-main}) as follows:
\beq\label{psi-main}
\psi (z, {\bf t})=e^{\xi ({\bf t}, z^{-1})}\, 
\frac{\tau ({\bf t}-[z])}{\tau ({\bf t})}.
\eeq
\end{theorem}

\noindent
{\it Proof.} The function 
$\hat \psi (z, {\bf t})=e^{-\Xi ({\bf t}, z)}\psi (z, {\bf t})$
explicitly given by (\ref{E7b}) is a double-Bloch function with
$N+1$ simple poles at the points $q_0, q_1, \ldots , q_N$ and
monodromy properties (\ref{mon3}). The linear space of functions
with such analytic properties has dimension $N+1$.
Denote 
\beq\label{sigma1}
\sigma ({\bf t})=\det S({\bf t})=
\det_{N\times N} \left (\delta_{ij}+B_i({\bf t})
\frac{\theta_1'(0)\, \theta_1(x\! +\! q_0\! +\! 
q_j\! -\! p_i)}{\theta_1(p_i-q_j)
\, \theta_1(x+q_0)}\right )
\eeq
for brevity and
consider the function
\beq\label{f1}
f(z, {\bf t})=e^{\xi ({\bf t}, z^{-1})-\Xi ({\bf t}, z)}\,
\frac{\tau ({\bf t}-[z])}{\tau ({\bf t})}=
\hat \psi^{(0)}(z, {\bf t})\, 
\frac{\sigma ({\bf t}-[z])}{\sigma ({\bf t})},
\eeq
where
$\hat \psi^{(0)} (z, {\bf t})=e^{-\Xi ({\bf t}, z)}
\psi^{(0)} (z, {\bf t})$. We want to show that
$f(z, {\bf t})=\hat \psi (z, {\bf t})$.
The idea of the proof is the same as 
that of the proof of Theorem \ref{theorem:detpsisol}:
to check that this function has the
same analytic properties as $\hat \psi (z, {\bf t})$, and thus
belongs to the same $(N+1)$-dimensional linear space.
Then it is enough to check the equality
$f(z, {\bf t})=\hat \psi (z, {\bf t})$ in $N+1$ points. The 
convenient choice is $0, p_1, \ldots , p_N$.

As we know, the function $\hat \psi^{(0)} (z, {\bf t})$ in
(\ref{f1}) is a double-Bloch function with monodromy properties
(\ref{mon3}), one simple pole at $z=q_0$ and one simple
zero at $z=q_0+x$. Let us prove that the function 
$\sigma ({\bf t}-[z])$ is a single-valued meromorphic function
on the torus with $N+1$ simple poles at the points $q_0\! +\! x, q_1, 
\ldots q_N$. To see this, we need its explicit determinant
representation which can be obtained from (\ref{sigma1}).
From Lemma \ref{lemma:omegaij} we find:
\beq\label{sigma2}
\exp \left (\sum_{k\geq 1}\frac{z^k}{k} \Bigl (
\Omega_k(q)-\Omega_k(p) \Bigr )\right )=
\frac{\theta_1(q) \theta_1(z-p)}{\theta_1(p)\theta_1(z-q)},
\eeq
hence
\beq\label{sigma3}
B_i({\bf t}-[z])=B_i({\bf t})
\frac{\theta_1(q_i) \theta_1(z-p_i)}{\theta_1(p_i)\theta_1(z-q_i)}.
\eeq
Plugging this into (\ref{sigma1}), we have:
\beq\label{sigma4}
\sigma ({\bf t}-[z])=
\det_{N\times N} \left (\delta_{ij}+
\frac{B_i({\bf t})\theta_1'(0)
\,\theta_1(q_i)}{\theta_1(p_i-q_j)\theta_1(p_i)}\cdot
\frac{\theta_1(z-p_i)
\theta_1(z\! -\! x\! -\! 
q_0\! +\! p_i \! -\! q_j)}{\theta_1(z-q_j)
\, \theta_1(z-x-q_0)}\right ).
\eeq
Note that we can write $\theta_1(z-q_j)$ instead of $\theta_1(z-q_i)$
in the denominator (as we have done in (\ref{sigma4}))
because the two matrices differ by a similarity
transformation. From (\ref{sigma4}) it is clear that
$\sigma ({\bf t}-[z])$ is indeed a single-valued meromorphic
function with simple poles at the points $q_0\! +\! x, q_1, \ldots ,
q_N$. Note that the function $f(z, {\bf t})$ 
is regular at $z=q_0+x$ because the pole of $\sigma ({\bf t}-[z])$
is canceled by the zero of $\hat \psi^{(0)} (z, {\bf t})$.
We thus conclude that the functions $\hat \psi^{(0)} (z, {\bf t})$
and $f(z, {\bf t})$ belong to the same $(N+1)$-dimensional
linear space.
It is obvious that $f(0, {\bf t})=\hat \psi (0, {\bf t})=1$.

So, it remains to prove that 
$f(p_i, {\bf t})=\hat \psi (p_i, {\bf t})$ for all
$i=1, \ldots , N$. To proceed, it is convenient to use some
more detailed notation introduced in the proof of
Theorem \ref{theorem:detpsisol}: 
$\tau^{(N)}({\bf t})=\tau^{(N)}({\bf t}|\{{\sf s}\} )$,
$\hat \psi^{(N)}(z, {\bf t})=\hat \psi^{(N)}(z, 
{\bf t}|\{{\sf s}\})$, etc, where
$$\{{\sf s}\}=\{\beta_1, \ldots , \beta_N; \, p_1, \ldots , p_N;\,
q_1, \ldots , q_N\}$$ is the set of parameters of the solution.
The set in which the triple $\beta_i, p_i, q_i$
is excluded is designated as $\{{\sf s}\}_i$:
$\{{\sf s}\}_i=\{{\sf s}\}\setminus \{\beta_i, p_i, q_i\}$.

We will prove the equalities $f^{(N)}(p_i, {\bf t})=
\hat \psi^{(N)}(p_i, {\bf t})$ by induction in $N$. The basis
of induction is the obvious equality $f^{(0)}(z, {\bf t})=
\hat \psi^{(0)}(z, {\bf t})$.
Next, we write (\ref{sol5a}) in a more explicit form:
\beq\label{sigma6}
\hat \psi^{(N)}(z, {\bf t})=
\frac{
\left |
\begin{array}{lclc}
\phi (z, -x') & \phi (z-q_1, -x') & \ldots & \phi (z-q_N, -x')
\\  &&& \\
B_1\phi (p_1, -x') & 1\! +\! B_1\phi (p_1\! -\! q_1, -x') & \ldots & 
B_1\phi (p_1\! -\! q_N, -x')
\\ &&& \\
B_2\phi (p_2, -x') & B_2\phi (p_2\! -\! q_1, -x') & \ldots & 
B_2\phi (p_2\! -\! q_N, -x')
\\ &&& \\
\vdots & \vdots & \ddots & \vdots 
\\ &&& \\
B_N\phi (p_N, -x') & B_N\phi (p_N\! -\! q_1, -x') & \ldots & 
1\! +\! B_N\phi (p_N\! -\! q_N, -x')
\end{array}
\right |}{\sigma^{(N)}({\bf t})\phi (z, -q_0)},
\eeq
where $x'=x+q_0$.
To find $\hat \psi^{(N)}(p_i, {\bf t})$, 
multiply the $(i+1)$th row by $B_i^{-1}$ and subtract it from the first
one. Then only one non-zero element remains in the first row,
and the $(N\! +\! 1)\times (N\! +\! 1)$ determinant reduces to
an $N\! \times \! N$ one:
\beq\label{sigma7}
\hat \psi^{(N)}(z, {\bf t}|\{{\sf s}\})\Bigl |_{z=p_i}
=
\frac{\sigma^{(N-1)}({\bf t}
|\{{\sf s}\}_i)}{\sigma^{(N)}({\bf t}|\{{\sf s}\})}\,
\hat \psi^{(N\! -\! 1)}(z, {\bf t}|\, \{{\sf s}\}_i)\Bigr |_{z=p_i}
\eeq
for all $i=1, \ldots , N$.
From the determinant representation (\ref{sigma4}) ,
it is immediately clear that the same relations hold for 
the values of the function $f^{(N)}(z, {\bf t})$ at the points
$p_i$. Therefore, from 
$f^{(N\! -\! 1)}(z, {\bf t})=\hat \psi^{(N\! -\! 1)}(z, {\bf t})$
it follows that
$f^{(N)}(z, {\bf t})=\hat \psi^{(N)}(z, {\bf t})$,
which completes the induction.
\square

The matrix $C_{ij}=\phi (x_i-y_j, z)$ is 
what is called ``elliptic Cauchy matrix''. Its determinant
is known:
\beq\label{detCij}
\det_{n\times n}\Bigl (\phi (x_i-y_j, z)\Bigr )
=\frac{(\theta_1'(0))^n\theta_1\Bigl (z+\sum\limits_{l=1}^n x_l-y_l
\Bigr ))}{\theta_1(z)\prod\limits_{k=1}^n \theta_1(x_k-y_k)}
\prod_{a<b}^n \frac{\theta_1(x_a-x_b)
\theta_1(y_b-y_a)}{\theta_1(x_a-y_b)\theta_1(x_b-y_a)}
\eeq
(see, e.g., paper \cite{PZ23}, which also contains some other 
important formulas related to elliptic Cauchy matrices).
This is the elliptic analogue of (\ref{c1}).
Similarly to Proposition \ref{proposition:N-sol},
with the help of this expression, one can represent 
the tau-function (\ref{tau-main}) for the solution with 
$N$ elliptic solitons in an alternative explicit form as
a sum of $2^N$ terms:
\beq\label{tau10}
\begin{array}{lll}
\tau ({\bf t})& =& \displaystyle{
e^{Q({\bf t})+L({\bf t})}
\left (\theta_1(x+q_0)+\! \sum_{m=1}^N \sum_{i_1< \cdots < i_m}^N
\!\!\! \theta_1 \Bigl (x\! +\! q_0\!  +\! \sum_{\gamma =1}^m 
(q_{i_{\gamma}}\! -\! p_{i_{\gamma}})\Bigr )\right. }
\\ && \\
&& \phantom{aaaaaaaaaaaaaaaaa}\displaystyle{ \left.
\times \prod_{\alpha =1}^m \Bigl (
\frac{B_{i_{\alpha}} ({\bf t}) \, \theta_1'(0)}{\theta_1
(p_{i_{\alpha}} -q_{i_{\alpha}})} \Bigr )\prod_{\mu <\nu}^m
A_{i_{\mu} i_{\nu}}
\right ),}
\end{array}
\eeq
where
\beq\label{Aab}
A_{ab}=\frac{\theta_1(p_a-p_b)\, 
\theta_1(q_b-q_a)}{\theta_1(p_a-q_b)\,\theta_1(p_b-q_a)}.
\eeq
The first three terms are
\beq\label{tau10a}
\begin{array}{lll}
\tau ({\bf t})& =& 
\displaystyle{
e^{Q({\bf t})+L({\bf t})} 
\left (
\theta_1 (x+q_0) +\sum_{i=1}^N 
\frac{B_{i} ({\bf t}) \, \theta_1'(0)}{\theta_1(p_{i} -q_{i})}
\, \theta_1(x\! +\! q_0 \! +\! q_i \! -\! p_i )
\right. }
\\ && \\
&& \displaystyle{ \left.
+\,\, \sum_{i<j}^N \frac{B_{i} ({\bf t})
B_{j} ({\bf t}) \, (\theta_1'(0))^2}{\theta_1(p_{i} -q_{i})
\theta_1(p_{j} -q_{j})}  \, A_{ij}\, 
\theta_1(x\! +\! q_0 \! +\! q_i \! +\! q_j \! -\! 
p_i \! -\! p_j ) \, +\, \ldots 
\right )}.
\end{array}
\eeq
The structure of the other terms is clear from
this example.

\subsection{Elliptic solitons via vertex operators}
\label{subsection:ell-vertex}

In this section we prove that the tau-function 
$\tau^{(N)}({\bf t})$ of $N$ elliptic solitons 
given by (\ref{tau10}) can be obtained by 
sequential action of the operators 
$e^{\tilde{\alpha}_i \hat X(p^{-1}_i; q^{-1}_i)}$, 
where $\hat X$ is the
same vertex operator (\ref{v1}) as in section 
\ref{subsection:vertex1}, to
the seed elliptic tau-function $\tau^{(0)}$ (\ref{tau0}).

More precisely, the elliptic analogue of Theorem 
\ref{theorem:vertex1} is as follows.

\begin{theorem}\label{theorem:vertex2}
The tau-function (\ref{tau10}) 
with $\beta_i = \alpha_i q_i/p_i$
is obtained as
\beq\label{v9}
\tau^{(N)}({\bf t})=
e^{\tilde \alpha_N \hat X(p^{-1}_N; q^{-1}_N)}
\, \cdots \, 
e^{\tilde \alpha_1 \hat X(p^{-1}_1; q_1^{-1})}\tau^{(0)}({\bf t}), \quad
\tilde \alpha_i =\frac{\alpha_i}{p_i-q_i},
\eeq
where $\tau^{(0)}({\bf t})$ is the 
``seed'' elliptic tau-function (\ref{tau0}).
\end{theorem}

\noindent
{\it Proof.}
Similarly to (\ref{v8}), we have:
\beq\label{v8a}
\begin{array}{lll}
\hat R^{(N)}&=& e^{\tilde \alpha_N \hat X(p^{-1}_N; q^{-1}_N)}
\, \cdots \, 
e^{\tilde \alpha_1 \hat X(p^{-1}_1; q_1^{-1})}
\\ && \\
&=&\left (1+\frac{\alpha_N}{p_N -q_N}\,
\hat X(p^{-1}_N; q^{-1}_N)\right ) \, \cdots \, 
\left (1+\frac{\alpha_1}{p_1 -q_1}\,
\hat X(p^{-1}_1; q^{-1}_1)\right )
\\ && \\
& =\, &
\displaystyle{
1+ \sum_{m=1}^N \sum_{i_1< \cdots < i_m}^N
\Bigl (\prod_{\gamma =1}^m 
\frac{\alpha_{i_{\gamma}}}{p_{i_{\gamma}}-
q_{i_{\gamma}}}\Bigr )
\hat X(p^{-1}_{i_m}; q^{-1}_{i_m})\, \cdots \, 
\hat X(p^{-1}_{i_1}; q^{-1}_{i_1})
}
\\ && \\
& =\, &
\displaystyle{
1+ \sum_{m=1}^N \sum_{i_1< \cdots < i_m}^N
\Bigl (\prod_{\gamma =1}^m 
\frac{\alpha_{i_{\gamma}}}{p_{i_{\gamma}}-
q_{i_{\gamma}}}\Bigr )\, \Bigl (\prod_{\mu <\nu }^m 
a_{i_{\mu}i_{\nu}}\Bigr )\, 
\hat X (p^{-1}_{i_1}, \ldots , p^{-1}_{i_m}; 
q^{-1}_{i_1}, \ldots , q^{-1}_{i_m}),
}
\end{array}
\eeq
where we have taken into account 
that $a_{ij}$ does not change under 
inversion of the variables.
So all that remains is to find out how the operator 
$\hat X^{(m)}\equiv 
\hat X (p^{-1}_1, \ldots , p^{-1}_m; q^{-1}_1, \ldots , q^{-1}_m)$
acts on the seed elliptic tau-function. We have:
$$
\begin{array}{l}
\displaystyle{
\hat X^{(m)}\tau^{(0)}({\bf t})=
\exp \left ( \sum_{l=1}^m \Bigl (\xi ({\bf t}, p_l^{-1})-
\xi ({\bf t}, q_l^{-1})\Bigr )\right )
\, \theta_1 \left ( x +q_0 +\sum_{l=1}^m (q_l-p_l)\right )
}
\\ \\ \phantom{aaaaaaaaaaaaaa}
\displaystyle{\times \,\,
\exp \left ( Q \Bigl ({\bf t} +\sum_{l=1}^m ([q_l]-[p_l])\Bigr )\right )
\,
\exp \left ( L \Bigl ({\bf t} +\sum_{l=1}^m ([q_l]-[p_l])\Bigr )\right )}.
\end{array}
$$
Generalizing equations (\ref{direct}), we get:
\beq\label{v10}
\begin{array}{l}
\displaystyle{
\exp \left (Q \Bigl ({\bf t} -\sum_{i=1}^m [p_i] +
\sum_{i=1}^m [q_i]\Bigr )\right )=e^{Q({\bf t})}
\Bigl (
\prod_{j=1}^m \frac{\theta'_1(0) (p_j -q_j)}{\theta_1(p_j-q_j)}\Bigr )
\Bigl (\prod_{i<j}^m \frac{A_{ij}}{a_{ij}}\Bigr )}
\\ \\
\displaystyle{\phantom{aaaaaaaaaaa}
\times \, \exp \left ( -\sum_{i=1}^m \Bigl (
\xi ({\bf t}, p_i^{-1})-\xi ({\bf t}, q_i^{-1})\Bigr )
+\sum_{i=1}^m \Bigl (\Xi ({\bf t}, p_i)-\Xi ({\bf t}, q_i)\Bigr )
\right )}
\end{array}
\eeq
and
\beq\label{v10a}
\exp \left (L \Bigl ({\bf t} -\sum_{i=1}^m [p_i] +
\sum_{i=1}^m [q_i]\Bigr )\right )=e^{L({\bf t})}
\prod_{i=1}^m \frac{q_i\, \theta_1(p_i)
\theta_1(q_0-q_i)}{p_i\, \theta_1(q_i)\theta_1(q_0-p_i)}.
\eeq
They can be proved by induction.
Then we get:
\beq\label{v11}
\begin{array}{l}
\displaystyle{
\tau^{(N)}({\bf t})=
\tau^{(0)}({\bf t})+\sum_{m=1}^N \sum_{i_1< \cdots <i_m}^N
\Bigl (\prod_{\gamma =1}^m \alpha_{i_{\gamma}}({\bf t})
\phi (q_0-p_{i_{\gamma}}, p_{i_{\gamma}}-q_{i_{\gamma}})\Bigr )
\frac{q_{i_{\gamma}}\, \theta_1(p_{i_{\gamma}})}{p_{i_{\gamma}}\, \theta_1(q_{i_{\gamma}})}}
\\ \\
\displaystyle{\phantom{aaaaaaaaaaaaaaaaaaaaaaaaaaaaa}
\times \, \Bigl (\prod_{\mu < \nu}^m A_{i_{\mu} i_{\nu}}\Bigr )\,
\tau^{(0)}\Bigl ({\bf t} +\sum_{\gamma =1}^m \bigl ([q_{i_{\gamma}}]
-[p_{i_{\gamma}}]\bigr ) \Bigr )},
\end{array}
\eeq
where
$\alpha_{i}({\bf t})=\alpha_i e^{\Xi ({\bf t}, p_i)-\Xi ({\bf t}, q_i)},
$
which is (\ref{tau10}) 
with $\beta_i = \alpha_i q_i/p_i$.
\square

\section{Degenerate cases}

\subsection{Trigonometric degeneration}

Let us adapt the general formulas from the previous section
to the degenerate case when $\tau \to i\infty$.
Taking into account that 
$$
\lim_{\tau \to +i\infty}\Bigl (e^{-i\pi \tau /4}\theta_1(x/\pi |\tau )
\Bigr )=2\sin x,
$$ 
the function $\theta_1(x)$ in all formulas 
can be substituted by $\sin x$. The functions $E_j(z)$ are
\beq\label{Ej-trig}
E_j(z)=\p_z^j \log (\sin z).
\eeq
In particular, 
$E_1(z)=\cot z$, $E_2(z)=-1/\sin^2z$.
Note that $E_1(\pm i\infty )=\mp i$ and $E_j(\pm i\infty )=0$
for all $j\geq 2$. 
The functions $\Omega_j (z)$ are given by the same 
formulas (\ref{E1}), (\ref{E2}) with $E_j(z)$ as in 
(\ref{Ej-trig}).
The degenerate Kronecker function reads
\beq\label{deg0}
\phi^{({\rm trig})} (z, x)=
\frac{\sin (z+x)}{\sin z \, \sin x}=\cot x +\cot z.
\eeq

\begin{figure}[t]
\centering{\includegraphics[scale=1.0]{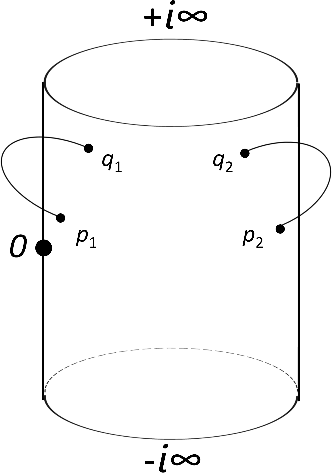}}
\vspace{1cm}
\caption{A cylinder with $N=2$ infinitely thin ``handles''.}
\label{figure:cylinder}
\end{figure}

The torus becomes  
an infinite cylinder shown in Fig. \ref{figure:cylinder}
with a parameter $z$ such that
$0 \leq {\rm Re} \, z < \pi$, $-\infty \leq {\rm Im} \, z \leq +\infty $
(the two sides of the strip, ${\rm Re} \, z=0$ and ${\rm Re} \, z=\pi$
are identified).
Regarded as a complex curve, this Riemann surface is the
Riemann sphere with a double point: the points $z=\pm i\infty$
are glued together by an infinitely thin handle.
This is clear 
from the expression for the Baker-Akhiezer function:
\beq\label{Psi-trig}
\begin{array}{lll}
\psi^{(0)} (z, {\bf t}) &
=& \displaystyle{
\exp \Bigl (\sum_{k\geq 1}t_k \Omega_k (z) \Bigr )\,
\frac{\sin (z-q_0 -x) \,
\sin (q_0)}{\sin (z-q_0) \, \sin (x+q_0)}}
\\ && \\
&=&\displaystyle{
\exp \Bigl (\sum_{k\geq 1}t_k \Omega_k (z) \Bigr )\,
\left (1-\frac{\sin z \, \sin x}{\sin (z-q_0)\sin (x+q_0)}\right )}.
\end{array}
\eeq
It is easy to see that the values of $\psi^{(0)}$ at the two
infinities are connected as
\beq\label{deg}
\psi^{(0)}(-i\infty , {\bf t})=\psi^{(0)}(+i\infty , {\bf t})
\eeq
for all ${\bf t}$. This
just means that 
the two points $\pm i\infty$ are glued into one
to form the double point at infinity. 
Note that the structure of the 
function $e^{-\Xi ({\bf t}, z)}
\psi^{(0)} (z, {\bf t})$ is completely similar to 
$e^{-\xi ({\bf t}, z)}\psi (k, {\bf t})$ from equation (\ref{sol2})
(at $N=1$): it is a linear combination of a constant function and
a function having a simple pole at $q_0$ and a simple zero at the
marked point (which is $k=\infty$ in (\ref{sol2}) and $z=0$ in
(\ref{Psi-trig})). This is clear from the second line in 
(\ref{Psi-trig}).

The tau-function of the ``seed'' solution
corresponding to this singular curve,  is given by
\beq\label{deg1}
\tau^{(0)} ({\bf t})=e^{Q({\bf t})+L({\bf t})}\sin (x +q_0).
\eeq
By construction, this is a solution of the one-soliton type, 
though realized
in a non-standard way.

\begin{remark}
One may ask why this solution essentially 
depends only on $x=t_1$, while the known soliton 
solutions depend on all the times. The reason is in the choice
of the local parameter. The fact is that the parameter $z$ 
on the cylinder does not match the parameter $k^{-1}$ on the 
Riemann sphere used for the construction of conventional 
soliton solutions. But, as is known, admissible 
changes of a local parameter lead to triangular 
linear transformations of times.
\end{remark}

More solitons on this ``trigonometric background'' are obtained
by attaching several infinitely thin handles 
to the cylinder in the similar way
as in the elliptic case (see Fig. \ref{figure:cylinder}). 
Without going into details, here are the analogues of formulas
(\ref{tau-main}), (\ref{sigma1}).
The tau-function of an $N$-soliton solution on the trigonometric
background is
\beq\label{tau-main1}
\tau^{(N)} ({\bf t})=\tau^{(0)} ({\bf t})\det_{N\times N}
\left (\vphantom{\int}
\delta_{ij} +B_i({\bf t}) \, 
\frac{\sin (x+q_0 +q_j-p_i)}{\sin (p_i-q_j)
\sin (x+q_0)}\right ),
\eeq
where the ``seed'' tau-function $\tau^{(0)} ({\bf t})$ is given
by (\ref{deg1}) and
\beq\label{deg3}
B_i ({\bf t})=\beta_i \,
\frac{\sin (q_0-q_i)\sin (p_i)}{\sin (q_0-p_i)\sin (q_i)}\,
e^{\Xi ({\bf t}, p_i)-\Xi ({\bf t}, q_i)}.
\eeq

Let us show that the tau-function (\ref{tau-main1})
is actually equivalent to some $(N+1)$-soliton tau-function
of the form discussed in Section 3. To this end, consider
the tau-function
\beq\label{deg4a}
\tilde \tau^{(N)}({\bf t})=e^{Q({\bf t})}\!
\det_{N\times N}
\left (\vphantom{\int} \delta_{jk} +B_j ({\bf t})\phi^{({\rm trig})}
(p_j-q_k, +i\infty ) 
\right ),
\eeq
where
\beq\label{deg4b}
\phi^{({\rm trig})}
(p_j-q_k, +i\infty )=\frac{e^{-i(p_j-q_k)}}{\sin (p_j-q_k)}.
\eeq
It can be regarded as a special case of (\ref{tau-main1}) 
obtained from it by shifting $x\to x+x_0$ and 
tending $x_0\to -i\infty$ simultaneously multiplying the tau-function
by a proper factor of the form $e^{\ell ({\bf t})}$,
where $\ell ({\bf t})$ is an $x_0$-dependent linear function
of times. Now consider the function 
\beq\label{deg4}
\tilde \tau^{(N+1)}({\bf t})=e^{Q({\bf t})}\!
\det_{(N\! +\! 1)\times (N\! +\! 1)}
\left (\vphantom{\int} \delta_{jk} +B_j ({\bf t})\phi^{({\rm trig})}
(p_j-q_k, +i\infty ) 
\right ),
\eeq
in which parameters with numbers from
$1$ to $N$ are the same as those of the function (\ref{tau-main1})
while the parameters $p_{N+1}$, $q_{N+1}$, $\beta_{N+1}$ are 
chosen in the following special way:
$$
p_{N+1}=+i\infty , \quad q_{N+1}=-i\infty , \quad
\beta_{N+1}=\frac{1}{2i}.
$$

\begin{proposition}
The tau-function (\ref{tau-main1}) is equivalent to 
the tau-function $\tilde \tau^{(N+1)}({\bf t})$, i.e.,
they are related as $\tau^{(N)}({\bf t})=e^{\ell ({\bf t})}
\tilde \tau^{(N+1)}({\bf t})$, where $\ell ({\bf t})$ is a
linear function of times.
\end{proposition}

\noindent
The proof consists in a direct verification using the trigonometric
version of equations (\ref{tau10}) or (\ref{tau10a}). For this
one needs the following limits:
$$
\begin{array}{lll}
B_{N+1}({\bf t})& =& 
\displaystyle{\beta_{N+1} \! \lim_{{\tiny \begin{array}{l}
p_{N+1}\to +i\infty \\ q_{N+1}\to -i\infty
\end{array}}} 
\left ( \frac{\sin (q_0-q_{N+1})
\sin p_{N+1}}{\sin (q_0-p_{N+1})
\sin q_{N+1}}\,
e^{\Xi ({\bf t}, p_{N+1})-\Xi ({\bf t}, q_{N+1})}\right )}
\\ && \\
&=& \beta_{N+1} e^{-2ix -2iq_0},
\\ && \\
A_{j, N+1}&=& 
\displaystyle{\lim_{{\tiny \begin{array}{l}
p_{N+1}\to +i\infty \\ q_{N+1}\to -i\infty
\end{array}}} 
\frac{\sin (p_j-p_{N+1})
\sin (q_{N+1}-q_j)}{\sin (p_j-q_{N+1})
\sin (p_{N+1}-q_j)}\, =\, e^{2i(p_j-q_j)}.}
\end{array}
$$

The function (\ref{deg4a}) is actually very close 
to the typical $N$-soliton tau-functions from Section 3 (see
(\ref{sol6})). They differ by the choice of local parameter.
Indeed, in terms of the parameters
$P_j =e^{2ip_j}$, $Q_k=e^{2iq_k}$ the matrix (\ref{deg4b})
acquires the form
$$
\phi^{({\rm trig})}
(p_j-q_k, +i\infty )=\frac{2i \, Q_k}{P_j-Q_k},
$$
which is a Cauchy matrix (multiplied by a diagonal matrix),
as in (\ref{sol6}). Passing to the new local parameter implies
a linear triangular transformation of the times.

\subsection{Rational degeneration}

It remains to discuss the further degeneration when both
periods tend to $\infty$. In this case the functions
$\theta_1(z)$ or $\sin (z)$ should be substituted just by $z$. 
The functions $E_j(z)$ are
$
E_j(z)=\p_z^j \log z
$
and $\Omega_j (z)=z^{-j}$, so $\Xi ({\bf t}, z)=\xi ({\bf t}, z^{-1})$
and all coefficients $\Omega_{ij}$ vanish.
The Kronecker function degenerates to
\beq\label{deg0a}
\phi^{({\rm rat})} (z, x)=
\frac{z+x}{z\, x}=\frac{1}{z} +\frac{1}{x}.
\eeq

The Baker-Akhiezer function for the ``seed'' solution is
\beq\label{Psi-rat}
\psi^{(0)} (z, {\bf t}) 
=
e^{\xi ({\bf t}, z^{-1})}
\frac{(z-q_0 -x) \,q_0}{(z-q_0) \,(x+q_0)}\, = \,
e^{\xi ({\bf t}, z^{-1})}
\left (1-\frac{z \, x}{(z-q_0)(x+q_0)}\right ).
\eeq
The tau-function is
\beq\label{tau-rat}
\tau^{(0)}({\bf t})=e^{-\xi ({\bf t}, q_0^{-1})}
(x+q_0).
\eeq
This solution is associated with the Riemann
sphere with a cuspidal singularity at $\infty$. 
To see this, it is more convenient to pass to the parameter
$k=z^{-1}$. In this case, the marked point will be $k=\infty$
and the cuspidal singularity will be at $k=0$. The Baker-Akhiezer
function (\ref{Psi-rat}) is then rewritten as
\beq\label{Psi-rat1}
\psi^{(0)} (k, {\bf t}) =
e^{\xi ({\bf t}, k)}\,
\left (1+\frac{q_0x}{(k-q_0)(x+q_0^{-1})}\right ),
\eeq
where we have changed $q_0\to q_0^{-1}$. According to the method
of Section 3.1, we
consider the linear space of functions
$\psi =\psi (k)$ that are meromorphic 
everywhere except infinity and such that:
\begin{itemize}
\item[$\mbox{a}$)]
The function $\psi (k) e^{-\xi ({\bf t}, k)}$ is regular at $k=\infty$;
\item[$\mbox{b}$)]
The function $\psi$ has not more than one simple pole at some
point
$q_0\in \CC$, 
and is holomorphic everywhere in the extended 
complex plane except $\infty$;
\item[$\mbox{c}$)]
The relation
\beq\label{cond2r}
\p_k \psi (k, {\bf t})\Bigr |_{k=0}=0
\eeq
holds for all {\bf t}.
\end{itemize}
Representing the function $\psi$ in the form
$$
\psi (k, {\bf t})=e^{\xi ({\bf t}, k)}\left (1+
\frac{w_1}{k-q_0}\right )
$$
with an yet unknown coefficient $w_1$, we can find it from 
the condition (\ref{cond2r}):
$$
\p_k \psi (k, {\bf t})\Bigr |_{k=0}=
x-\frac{w_1x}{q_0}-\frac{w_1}{q_0^2}=0,
$$
hence 
$\displaystyle{
w_1=\frac{q_0x}{x+q_0^{-1}}}
$ and we obtain the function (\ref{Psi-rat1}).
The condition (\ref{cond2r}) just means that at $k=0$ there is
a cuspidal singularity. 

Further, attaching infinitely thin handles to this
background, one obtains the
rational analogue of equation (\ref{tau-main1}):
\beq\label{tau-main2}
\tau^{(N)} ({\bf t})=\tau^{(0)} ({\bf t})\det_{N\times N}
\left (\vphantom{\int}
\delta_{ij} +B_i({\bf t}) \, 
\frac{x+q_0 +q_j-p_i}{(p_i-q_j)
(x+q_0)}\right ),
\eeq
where the ``seed'' tau-function $\tau^{(0)} ({\bf t})$ is given
by (\ref{tau-rat}) and
\beq\label{deg3a}
B_i ({\bf t})=\beta_i \,
\frac{(q_0-q_i)p_i}{(q_0-p_i)q_i}\,
e^{\xi ({\bf t}, p_i)-\xi ({\bf t}, q_i)}.
\eeq
This solution is a specific ``mixture'' of the simplest rational
solution and trigonometric (soliton-like) ones. 

\section{Conclusion}

In this article, we have suggested an approach to elliptic soliton
solutions to the KP hierarchy which allows one to construct them
entirely along the lines of the general algebra-geometric methods
developed in the works by Novikov, Krichever, Dubrovin and others.
Basic objects of this approach are Baker-Akhiezer functions
on finite genus algebraic curves over $\CC$ (Riemann surfaces).
The key idea is to use the fact  
that Baker-Akhiezer functions $\psi$ satisfy linear 
differential equations with respect to parameters characterizing
their essential singularities. This implies compatibility of the
linear equations which is equivalent to some nonlinear integrable
equations. So, instead of solving a nonlinear problem 
directly one should first solve linear ones for $\psi$, and then
the corresponding solution to one or another 
nonlinear equation can be extracted 
from $\psi$ (namely, from coefficients of its expansion in a series
near some marked point). 

From an alternative point of view, elliptic solitons 
serve as yet another nontrivial explicit example of constructing 
exact solutions of integrable hierarchies by sequential 
action of B\"acklund-Darboux transformations 
on a ``seed'' tau-function. 

In this paper, we have limited ourselves 
to considering the KP hierarchy only. However,
elliptic solitons in Toda lattice and difference KP equation can
be more or less straightforwardly constructed within the same 
approach. The only difference is that instead of 
meromorphic differentials of
the second kind (with a single high order pole at $z=0$) one should 
work with differentials of the third kind (``dipole'' differentials)
having two simple poles with opposite residues.
Apparently, almost all formulas related to this have 
already appeared in works \cite{NA10,Y-KN13}, 
they only lacked a proper interpretation.

Another possible generalization, which we have 
not considered here for lack of space, is to
impose on the $\psi$-function $N$ linear conditions 
similar to (\ref{cond2a}) but involving
linear combinations of $\psi$-values at more than two points.
During the construction of the corresponding 
solution, nothing will change fundamentally, 
only the determinant will now have to be taken 
of a matrix, which is a linear 
combination of elliptic Cauchy matrices rather than a single one.
Of course, this problem is technically more difficult. 
However, formulas from the paper \cite{Y-KN13}, 
the results of which seem to correspond to just such a situation, are encouraging that here, too, the final expression 
for the tau-function can be written in 
not so intricate form as one might expect.

Finally, soliton-like solutions of the 
BKP hierarchy on an elliptic background, 
presented in the recent paper \cite{SF26}, 
are of great interest. It would be instructive to 
obtain them by the method used in the present paper.
However, the matter is complicated by the fact 
that the algebra-geometric solutions of the BKP 
hierarchy are constructed using algebraic curves 
with holomorphic involution having exactly two fixed points.
The simplest such curve has genus 2, and the factor-curve 
with respect to the involution is just 
an elliptic curve, which probably
can be identified with our torus $\TT$. Moreover, BKP tau-functions
are expressed through Prym (rather than Riemann) 
theta-functions, and they are square roots of KP tau-functions.
Accordingly, solitonic BKP tau-functions corresponding to singular 
curves are represented as pfaffians rather than determinants.
It would be instructive to observe all this explicitly
on the example of elliptic solitons.

\section*{Appendix: Elliptic functions}
\addcontentsline{toc}{section}{Appendix: Elliptic functions}
\def\theequation{A\arabic{equation}}
\setcounter{equation}{0}

The odd Jacobi theta-function $\theta_1 (u)=
\theta_1 (u|\tau )$ is defined by the infinite 
series 
\beq\label{Bp1}
\begin{array}{l}
\theta _1(u)=-\displaystyle{\sum _{k\in \z}}
\exp \left (
\pi i \tau (k+\textstyle{\frac{1}{2}})^2 +2\pi i
(u+\frac{1}{2})(k+\textstyle{\frac{1}{2}})\right ),
\end{array}
\eeq 
where $\tau$ is a complex parameter (the modular parameter) 
such that ${\rm Im}\, \tau >0$. 
The other three Jacobi theta-functions 
\beq\label{even}
\begin{array}{l}
\theta_2(u)=\theta_1(u+\frac{1}{2}),
\\ \\
\theta_3(u)=e^{\pi i (u+\tau /4)} \theta_1 (u+\frac{\tau +1}{2}),
\\ \\
\theta_4(u)=-ie^{\pi i (u+\tau /4)} \theta_1 (u+\frac{\tau}{2})
\end{array}
\eeq
are even.
The infinite product representation for the $\theta_1(u)$ reads: 
\beq
\label{infprod}
\theta_1(u|\tau)=2q^{\frac{1}{4}}\sin (\pi u)
\prod_{n=1}^\infty(1-q^{2n})(1-q^{2n}e^{2\pi i u})(1-q^{2n}e^{-2\pi i u}),
\eeq 
where $q=e^{\pi i \tau}$.
The monodromy properties of the odd theta-function are as follows:
\beq\label{mon}
\theta_1(u+1)=-\theta_1(u), \qquad 
\theta_1(u+\tau ) =-e^{-\pi i (2u +\tau )} \theta_1(u).
\eeq
For completeness, we note that the Weierstrass $\sigma$-function
with quasiperiods $1$ and $\tau$ is expressed through the 
odd Jacobi theta-function as follows:
\beq\label{sigma}
\sigma (z)=e^{\eta z^2}\frac{\theta_1(z)}{\theta_1'(0)},
\eeq
where 
$\eta =-\frac{1}{6}\, \theta_1^{'''}(0)/\theta_1'(0)$.
For a more detailed account of various 
properties of the theta-functions
see \cite{Akhiezer,Takebe,KZ15}. 

The Kronecker function is defined as follows:
\beq\label{kronecker}
\phi (z, u)=\frac{\theta_1'(0) \theta_1(z+u)}{\theta_1(z)\theta_1(u)}.
\eeq
It has a simple pole at $z=0$ with the residue 1:
$
\res_{z=0}\phi (z, u)=1.
$

In the main text we also use the function 
\beq\label{E1a}
E_1(z)=\frac{\theta_1'(z)}{\theta_1(z)} =\p_z \log \theta_1(z)
\eeq
and its higher analogues 
$
E_j(z)=\p^j_z \log \theta_1(z)$ with $j\geq 2$.
The monodromy properties of $E_1(z)$ are
\beq\label{E2a}
E_1(z+1)=E_1(z), \qquad E_1(z+\tau )=E_1 (z)-2\pi i.
\eeq
The functions $E_j(z)$ with $j\geq 2$ are double-periodic with
periods $1$ and $\tau$. Note also that the function $E_1$ is
connected with the Weierstrass $\zeta$-function 
$\zeta (z)=\p_z \log \sigma (z)$ with
quasi-periods $1$ and $\tau$ as follows:
$
E_1(z)=\zeta (z) -2\eta z 
$. 

\section*{Acknowledgments}

The study was implemented in the framework of 
the Basic Research Program at HSE University (HSE-BR-2027-008).

\addcontentsline{toc}{section}{Acknowledgments}

%The work of A.Z. is an output of a research project 
%implemented as a part of the Basic Research Program 
%at the National Research University Higher School 
%of Economics (HSE University).

\end{document}